\documentclass[10pt, aps, rmp, twocolumn, superscriptaddress, floatfix]{revtex4-2}

\usepackage{changepage}
\usepackage{mathtools}
\usepackage[english]{babel}
\usepackage{mlmodern}
\usepackage{graphicx}\graphicspath{{./}{./figures}}
\usepackage{booktabs}
\usepackage{mleftright}
\usepackage{tabularx}

\usepackage{calrsfs}
\usepackage{silence}
\usepackage{amssymb}
\usepackage{siunitx}
\usepackage[usenames,dvipsnames]{xcolor}

\setcitestyle{numbers,square,comma}

\makeatletter
\def\NAT@cmprs{\@ne}
\makeatother

\usepackage[hidelinks]{hyperref}
\usepackage{pdfpages}
\usepackage{pgffor}
\makeatletter
\AtBeginDocument{\let\LS@rot\@undefined}%
\makeatother
\input{SM-labels}

\makeatletter
\newcommand{\subfigref}[2][]{%
  \@ifpackageloaded{hyperref}{%
    \hyperref[#2]{\autoref*{#2}#1}%
  }{%
    Figure~\ref{#2}#1%
  }%
}
\makeatother

\providecommand{\CSL}{Complex Systems Lab, Universitat Pompeu Fabra, Dr Aiguader 88, 08003 Barcelona, Spain.}
\providecommand{\ICREA}{Institució Catalana de la Recerca i Estudis Avançats (ICREA), Pg. Lluís Companys 23, 08010 Barcelona, Spain.}
\providecommand{\IBE}{Institut de Biologia Evolutiva, CSIC-UPF, Pg. Marítim de la Barceloneta 37, 08003 Barcelona, Spain.}
\providecommand{\SFI}{Santa Fe Institute, 1399 Hyde Park Road, Santa Fe, NM 87501, United States.}

\begin{document}

\title{Complexity as an evolutionary response to parasites}

\author{Marco Tuccio}
\affiliation{\CSL}
\affiliation{\IBE}

\author{Luis Seoane}
\affiliation{\IBE}

\author{Ricard Sol\'{e}}
\email[Corresponding author, ]{ricard.sole@upf.edu}
\affiliation{\CSL}
\affiliation{\IBE}

\affiliation{\ICREA}
\affiliation{\SFI}

\begin{abstract}
Can parasites drive the evolution of biological complexity? By acquiring additional machinery that reduces susceptibility to infection at the expense of replication efficiency, hosts can suppress the very selective pressure that favors such innovations. Here we develop a minimal theoretical framework to explore the consequences of this ecological–evolutionary feedback. We show analytically that increasing parasite efficiency initially reduces host abundance but, beyond a threshold, promotes complexity while maintaining nearly constant host and parasite densities. Within this regime, the response of complexity is determined by the protection it provides, independently of its replication cost and acquisition rate. Extending the model to multiple complexity classes reveals that parasitic pressure initially promotes diversity before driving populations towards maximal complexity. Counterintuitively, relatively weak but beneficial defenses can sustain the greatest complexity. Our results identify a mechanism by which parasitism can act as an endogenous driver of costly complexity, without requiring genetic drift or increasingly complex external environments.
\end{abstract}
\maketitle

\section{Introduction}

Why does evolution produce complex organisms at all? Living systems carry far more machinery than the minimum needed to copy themselves, which must be replicated in every generation. This results in a recurring cost which selection acting on replication speed alone systematically strips away \cite{mills1967extracellular}. If natural selection only rewards efficiency, small fast replicators should displace their more complex variants. Yet complexity persists and has been rising over the evolutionary history of life. 

Two general readings can explain this: either something drives the growth of complexity \cite{Lynch2007-xe} or we are just observing what one should expect when nothing does \cite{Gould2011}. In the latter view, complexity is just a tolerated trait. If selection is weak relative to drift, extra complexity can fix despite its cost~\cite{kimura1962probability}, as a distribution bounded below and unbounded above can only spread upward~\cite{gould1988trends, mcshea1994mechanisms}. On the alternative view, complexity is the result of selection from some \textit{exogenous} environmental drivers. Fluctuating environments reward organisms with extra machinery able to buffer variation~\cite{levins1968evolution, lewontin1969population}. In fixed environments, genomes accumulate information about them until maximally extracted \cite{adami2000evolution, wagensberg2000complexity}, such that increased environmental complexity can select for more complex organisms \cite{seoane2018information}.

Here we study a possible third view. What if evolving biotic systems generate \textit{endogenous} selective pressures towards complexity? Parasites may be key. In this context, parasites might be an inevitable outcome of evolved complexity \cite{koonin2017inevitability, iranzo2016inevitability,sole2024fundamental}. The relevance of these elements is fairly well supported by their ubiquity in biological systems, where they exert strong selective pressures on their hosts \cite{Little2002, SoleElena2018} and might have been around since the Last Universal Common Ancestor \cite{Koonin2022-ao, Krupovic2020-dj}.

A broad range of theoretical and computational studies has shown that host-parasite coevolution reshapes genetic architectures and enhances evolvability \cite{LenskiAdami2003,Adami2006}, with parasites linked to the emergence of sex \cite{HamiltonTanese1990}, increased exploratory dynamics in evolutionary processes \cite{Hillis1990} and transitions toward mutualistic interactions \cite{IkegamiKaneko1990}. Empirical, computational and theoretical work, ranging from in vitro RNA evolution to large-scale genomic analyses, supports their role in promoting diversity and innovation \cite{elena2007virus, elena2016evolutionary, forterre2006origin, koonin2016viruses, zaman2014coevolution, seoane2023turing, yoshiyama2020, ichihashi2013}. This influence extends to prebiotic evolution, where the emergence of parasitic replicators is expected in any sufficiently rich molecular system \cite{Little2002-sf,Koonin2017-bc,Iranzo2016-ll}. In artificial life simulations, host-parasite interactions are observed to endogenously promote the complexity of hosts \cite{seoane2023turing, Zaman2014-vc}.

Why would parasites promote complexity? We assume that more complex hosts have higher chances of obtaining defense mechanisms against parasites. Defense machinery is built by adding new parts \cite{Doron2018-nj, Labrie2010-fm} and carries a fitness cost \cite{Lenski1985-if}, with a repertoire that correlates with genome size and viral threat \cite{Tesson2022-db}. This machinery is widespread \cite{Hampton2020-ya} and ancient \cite{Doron2018-nj}, and is frequently lost on short evolutionary time scales \cite{Bernheim2020-mj}, so that its persistence highlights the ubiquitous presence of parasitic pressure. Eco-evolutionary models show that resistant and susceptible phenotypes can coexist when the cost and benefit of resistance balance \cite{Gillespie1975-ne, Antonovics1994-go, Bowers1994-rp} and that the outcome depends on the curvature of the trade-off between resistance and its fitness cost \cite{Boots1999-pb}. Recent models study the number of anti-phage systems a cell carries against a counter-adapting phage population, and find that the arms race sustains a finite arsenal on each side, below the maximum possible \cite{Kimchi2024-nt} and set by the point at which the metabolic cost of an additional defense system exceeds the protection it buys \cite{Ispolatov2025-it}.

Under our operational definition, complexity behaves as a costly form of resistance, and the models above already show that parasites can maintain costly resistance and that its fate depends on the shape of the trade-off \cite{Antonovics1994-go, Bowers1994-rp, Boots1999-pb}. For two host strains, Bowers et al.\ \cite{Bowers1994-rp} also find an ordered sequence of outcomes as the pathogen threshold varies: susceptible hosts alone, a mixture of the two strains in varying proportions, and resistant hosts alone. In this work hosts instead move up a ladder of many complexity classes by mutation, and we follow the whole distribution of complexity under a self-regulating parasite load, without the parasite counter-adaptation of arsenal models \cite{Kimchi2024-nt, Ispolatov2025-it}. We recover the two-strain sequence and extend it, in closed form, to any number of classes. Hosts first answer parasites as a whole population, by declining in number while their complexity stays at mutation--selection balance. Above a second threshold total host density is fixed and every further increase in parasite efficiency is absorbed by complexity alone, until the population is fully complex. Along this sequence, complexity follows a truncated Poisson distribution, maintained by mutation, whose total responds to parasites at a rate set by the protection alone, independently of its cost and of the mutation rate. Complexity peaks at the weakest protection that still outweighs its cost, and how cost and protection are spread across the classes sets the shape of the distribution, down to the two coexisting extremes found for decreasingly costly resistance \cite{Boots1999-pb}.

An important feedback loop connects the evolution of
complexity with the ecological dynamics of parasitism.
If additional complexity provides protection against
infection, its accumulation can limit parasite proliferation,
thereby weakening the very selective pressure that favoured
its emergence. How does this feedback determine the level
of complexity maintained within a population? How does
complexity respond to increasing parasite efficiency?
Is the evolutionary outcome primarily determined by the
cost of complexity or by the protection it provides?

To address these questions, we adopt an operational
definition of complexity without committing to a particular
measure. Complexity might refer to the genome length of
a prebiotic replicator
\cite{mills1967extracellular,ichihashi2013,yoshiyama2020},
the number of genes in a prokaryote
\cite{lynch2003origins}, or the presence of additional
metabolic machinery \cite{Lane2010-kd}.
The common feature is that additional components impose
a replication cost while potentially providing protection
against parasites. In our minimal framework, hosts acquire
new components through mutation, with each additional
component reducing their infection rate by an amount $a$,
which represents the average protective benefit of acquiring
extra machinery
\cite{van-Houte2016-jf,Bernheim2020-mj,Doron2018-nj}.

We first explore this ecological and evolutionary feedback
using a minimal model involving two classes of replicators
differing in their complexity. We then extend our framework
to multiple complexity classes, addressing not only the
emergence of complexity but also the diversity of forms
that parasitic interactions can sustain. Our aim is to
identify the general conditions under which evolving
systems can generate their own selective pressures towards
complexity, without invoking genetic drift or an
increasingly complex external environment.

\begin{figure}[t]
    \centering
    \includegraphics[width=\linewidth]{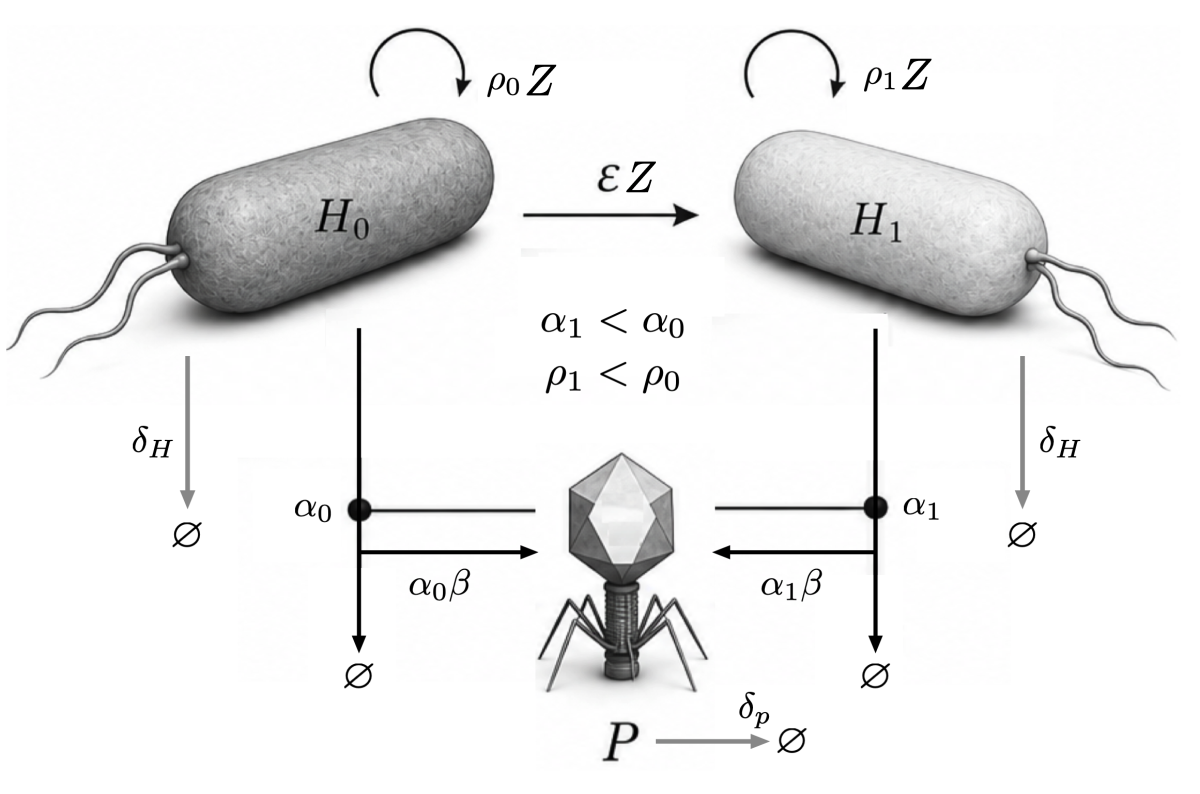}
    \caption{\footnotesize\textbf{Parasite-driven evolution of host complexity.}
    Hosts replicate using a finite supply of free resources $Z$. Simple hosts
    $H_0$ replicate at rate $\rho_0 Z$, and a fraction $\epsilon$ of their
    offspring are complex hosts $H_1$, which replicate more slowly,
    $\rho_1<\rho_0$. Parasites $P$ infect each host class through
    $P+H_i\xrightarrow{\alpha_i}(\beta+1)P$ ($i=0,1$): an infection
    consumes one host and produces $\beta$ additional parasites, while the
    original parasite remains. Complexity reduces susceptibility
    ($\alpha_1<\alpha_0$) at a replication cost
    $r=\rho_0-\rho_1>0$. The protection gained is
    $a=\alpha_0-\alpha_1>0$, so the growth advantage of simple over complex
    hosts is $f_0-f_1 = rZ - aP$, which shrinks as parasites become more
    abundant. Host and parasite losses at rates $\delta_H$ and
    $\delta_P$, respectively, are omitted from the schematic.}
    \label{fig:scheme}
\end{figure}

\section{Minimal model}\label{sec:coremodel}

We start studying the simplest situation where the loop between complexity and parasites can close. Two host classes, one simple and one complex, self-replicate under a finite supply of resources. The two host classes are infected by one kind of parasite. Hosts $H$ copy themselves at a rate $\rho$ and parasites $P$ hijack the copying machinery of a host to make $\beta$ copies of themselves at an infection rate $\alpha$
\begin{align}
    H &\xrightarrow[]{\rho}2H \label{eq:rxn1}, \\
    P + H &\xrightarrow[]{\alpha} (\beta+1) P. \quad \label{eq:rxn2}
\end{align}
Hosts pay a fitness cost per infection, which we represent as losing a host for each infection event, considering parasites as predators that lead to host death. Parasites feed on hosts and hosts feed on free resources. Hosts come in two classes: simple hosts $H_0$ that replicate at a rate $\rho_0$ and are infected at a rate $\alpha_0$ and that can turn into complex hosts $H_1$ at a small rate $\epsilon$. Complex hosts carry extra machinery, which costs replication speed but can buy protection against infection. With $\rho_1$ the complex hosts replication rate and $\alpha_1$ their infection rate, we define the fitness cost and the shielding gained via complexity as  
\begin{align}
    r &\equiv \rho_0 - \rho_1 > 0 \;\;(\text{cost}),  \\
    a &\equiv \alpha_0 - \alpha_1 > 0 \;\;(\text{shielding}).
\end{align}
Complexification is one way: once a simple host mutates into a complex type it does not go back. We set $\rho_0 = \alpha_0 = 1$ fixing replication and infection timescales with respect to the simple hosts, then $\rho_1 = 1-r$ and $\alpha_1 = 1-a$ with $r < 1$ and $a < 1$. Setting a carrying capacity $K=1$ throughout the rest of the treatment, setting $\delta_H$ and $\delta_P$ as the host and parasites decay rates, the dynamics are\footnote{In our simplified model, we do not introduce extra compartments dealing with "infected" versus "uninfected" hosts, which is a standard in modeling virus dynamics \cite{nowak2000virus}. However, our model can be recovered from the extended susceptible-infected scheme under the assumption of rapid infection-production dynamics (see SM, Sec.~\ref{sm:SIreduction}).}:
\begin{align}
  {dH_0 \over dt}&= 
    H_0[(1-\epsilon)Z - P - \delta_H], 
    \label{eq:H0}
    \\  
  {dH_1 \over dt}&= 
    H_1 [(1-r)Z  - (1-a) P   - \delta_H] + \epsilon Z H_0, 
    \label{eq:H1}
    \\  
     {dP \over dt} &= 
    P[\beta (H_0 + (1-a)H_1) - \delta_P]; 
    \label{eq:P}
\end{align}
where $\Sigma = H_0 + H_1$ is the total host population and $Z = 1 - \Sigma$ represents free resources. We work in the weak-mutation regime where $0 < \epsilon \ll r$ and assume ${(1-\epsilon)>\delta_H}$ so that hosts can persist without parasites.
We define the susceptible host population
\begin{equation}
    S \equiv H_0 + (1-a)H_1 = \Sigma(1-ax_1), 
    \label{eq:S}
\end{equation}
where $x_1 \equiv H_1/\Sigma$ is the complex host fraction. We also define the parasite proliferation rate: 
\begin{equation}
    \kappa \equiv \delta_P / \beta. 
    \label{eq:kappa}
\end{equation}
And measure the parasites replication efficiency through their basic reproduction number, $R_0$:  
\begin{equation}
    R_0 = S(0)/\kappa. 
    \label{eq:basic_para_repro}
\end{equation}

Apart from the trivial empty state, which is unstable, Eqs.\eqref{eq:H0}-\eqref{eq:P} settle in three main possible equilibria:
\begin{itemize}
    \item $E_0$: $H_0, H_1 > 0$ and $P = 0$ (parasite free);
    \item $E_M$: $H_0, H_1, P > 0$ (mixed coexistence);
    \item $E_C$: $H_0 = 0$ and $H_1, P > 0$ (fully complex hosts).
\end{itemize}
When $P > 0$ the parasites steady state $\dot P = 0$ forces 
\begin{equation}
    S^* = \kappa
    \label{eq:skappa}
\end{equation}

\begin{figure}
    \centering
    \includegraphics[width=\linewidth]{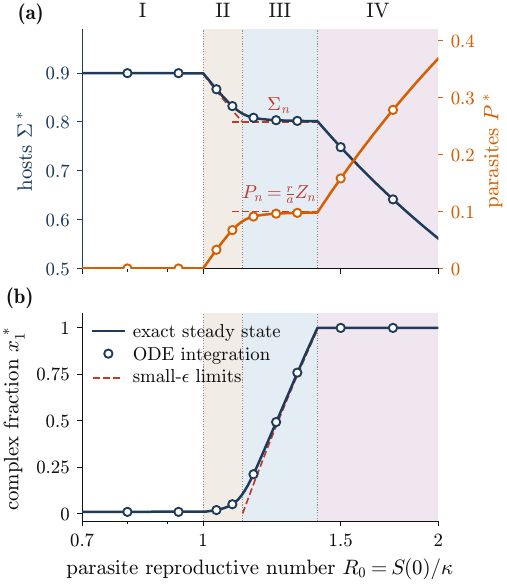}
     \caption{
    Steady state of Eqs.~\eqref{eq:H0}--\eqref{eq:P} against parasite basic reproduction number $R_0 = S(0)/\kappa$ 
    (a) Total hosts $\Sigma^*$ (left axis) and parasites $P^*$ (right axis). (b) Complex fraction $x_1^*$.
    Solid: exact steady state; circles: long ODE integrations; dashed red: the $\epsilon \to 0$ limits of each regime (SM, Sec.~\ref{sm:minimal}).
    I: no parasites. II: parasites deplete the hosts, $\Sigma^* \simeq \kappa$, and complexity stays at mutation--selection balance. III: host density and parasite load freeze at $\Sigma_n$ and $P_n$ while the complex fraction rises linearly in $\kappa = S(0)/R_0$. IV: all hosts complex; density falls as $1/R_0$ again.
    $r = 0.1$, $a = 0.2$, $\epsilon = 10^{-3}$, $\delta_H = 0.1$.}
    \label{fig:regimes_minimal}
\end{figure}

At coexistence, parasites reduce the susceptible host
density to their proliferation threshold, $S^*=\kappa$.
This condition is analogous to Tilman's $R^*$ rule
\cite{Tilman1982}, the endemic threshold in epidemiology
\cite{AndersonMay1981}, and Volterra's principle that
predator parameters determine prey abundance
\cite{Volterra_26,Takeuchi1983-eb,Holt1985-id}.
In our model, this condition can be satisfied in two
ways (Eq.~\eqref{eq:S}): by reducing total host density
$\Sigma$ or by increasing the fraction of complex hosts
$x_1$. The latter obeys (SM, Sec.~\ref{sm:minimal})
\begin{equation}
    {dx_1\over dt}=Z(1-x_1)(\epsilon-sx_1),
    \label{eq:x_1}
\end{equation}
where $s$ is the effective cost of complexity per
replication event.
\begin{equation}
    s \equiv r - a{P \over Z}
    \label{eq:s_cpx_cost}
\end{equation}
Eq.\eqref{eq:x_1} has two fixed points: 
\begin{equation}
    x_1^* = \frac{\epsilon}{s} \quad (s > \epsilon), \qquad x_1^* = 1 \quad (s < \epsilon).
    \label{eq:mt-x1fixed}
\end{equation}
The fraction of complex hosts is either a monotonously growing function of parasites present, or $1$. 

The system exhibits four distinct regimes depending
on the parasite's basic reproduction number $R_0$
(Fig.~\ref{fig:regimes_minimal}):

\medskip
\noindent $\bullet$ \textbf{Regime I}, $R_0<1$:
Parasites cannot invade. The fraction of complex hosts
$x_1$ is determined by mutation--selection balance alone,
corresponding to the parasite-free equilibrium $E_0$.

\medskip
\noindent $\bullet$ \textbf{Regime II},
$1<R_0<R_0^\dagger$:
Parasites invade, reducing total host abundance while
the complex fraction remains close to its
mutation--selection balance. Parasite abundance increases
with $R_0$, defining a mixed equilibrium $E_M$ dominated
by simple hosts.

\medskip
\noindent $\bullet$ \textbf{Regime III},
$R_0^\dagger<R_0<R_0^\ddagger$:
Beyond a critical threshold, hosts respond to increasing
parasite efficiency by becoming more complex.
The complex fraction increases linearly with decreasing
$\kappa=S(0)/R_0$, while both host and parasite densities,
$\Sigma^*$ and $P^*$, remain approximately constant.
Increasing parasitic pressure is thus absorbed by
increasing complexity rather than declining host abundance.

\medskip
\noindent $\bullet$ \textbf{Regime IV},
$R_0>R_0^\ddagger$:
The population becomes fully complex ($x_1^*=1$).
Once this evolutionary response is saturated, further
increases in $R_0$ result in declining host abundance.

\medskip
Below, we explore these four regimes in detail. It is convenient to work in terms of $R_0$ as referred to the parasite free state $R_0 = S(0)/\kappa$ and since $S(0)$ is a fixed quantity that depends on host parameters we will study the behavior at increasing parasites $R_0$ by utilizing decreasing $\kappa$ as our order parameter.

\begin{figure}
    \centering
    \includegraphics[width=\linewidth]{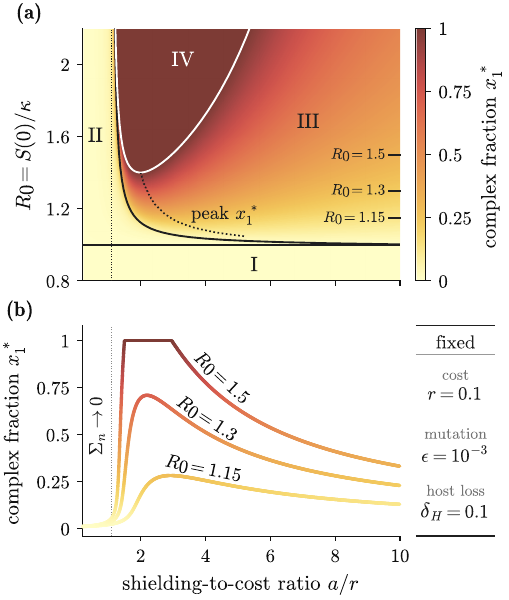}
    \caption{
    \textbf{(a)} Complex fraction $x_1^*$ against the shielding-to-cost ratio $a/r$ and parasite efficiency $R_0$. White lines: regime boundaries in the $\epsilon \to 0$ limit; dotted: the $a/r$ of maximal $x_1^*$ at each $R_0$; ticks mark the slices in (b).
    \textbf{(b)} $x_1^*$ against $a/r$ at fixed $R_0$. Complexity grows as $1/a$ towards weaker defenses. The gain is capped because the host density $\Sigma_n = K - a\delta_H/(a-r)$ that sustains regime III vanishes as $a/r$ approaches this threshold. Below $a/r = (1-\epsilon/r)/(1-\epsilon-\delta_H)$ (dotted vertical line) regime III no longer exists: parasites only deplete the hosts, $\Sigma \simeq \kappa$, and complexity stays at mutation--selection balance. The peak sits just above this threshold, where defenses are worth the cost.
    }
    \label{fig:fig3}
\end{figure}

\subsection{Regime $I$: parasites free} 

For the parasites to invade, we want a positive parasitic population $P^* > 0$. When this condition doesn't hold and $P^* = 0$ then $s=r$ and the population sits at classical mutation selection balance with 
\begin{equation}
    x_1 = \frac{\epsilon}{r}, \qquad Z_I = \frac{\delta_H}{1-\epsilon}, \qquad \Sigma_I = 1 - Z_I .
    \label{eq:mt-I}
\end{equation}
and in the weak-mutation regime the population is almost entirely simple, as one expects when selection acts on replication speed alone \cite{mills1967extracellular}. A parasite injected in this population grows at a rate $\beta (S_I - \kappa)$, where
\begin{equation}
    S(0) \equiv S_I = \Sigma_I \left( 1-\epsilon {a \over r} \right)
\end{equation}
When $\kappa < S_I$ the parasites invade and the transition is transcritical, as the parasites growth rate at $E_0$ is an exact eigenvalue of the Jacobian and changes sign at the same threshold (SM, Sec.~\ref{sm:minimal}). 

\subsection{Regimes $II$ and $III$: coexistence} 

When $\kappa < S_I$ and $P^* > 0$ the parasites steady state pins $S^*=\kappa$ as in Eq.\eqref{eq:S}. $S^*$ offers two currencies through which it can be pinned at a decreasing $\kappa$: either by lowering the total host population or by increasing host complexity. Along the mixed equilibrium $E_M$ the simple hosts equilibrium sets $P = (1-\epsilon)Z - \delta_H$: The higher parasite load is directly proportional to more free resources. Solving $S = \Sigma(1-ax_1)$ and substituting in $x_1 = \epsilon / (r - aP/Z)$ with $\epsilon \to 0$ returns
\begin{equation}
    (\Sigma - \kappa)(a\delta_H - (a-r)Z) = 0
\end{equation}
This corresponds to two modalities on how the host population responds to decreasing $\kappa$ (increasing parasite pressure) 
\begin{equation}
    \Sigma^* = \kappa
    \qquad\text{or}\qquad
    Z^* = Z_n \equiv \frac{\delta_H}{1 - r/a},
    \label{eq:mt-lines}
\end{equation}
These correspond to two straight lines in the $(R_0,Z)$ plane in Fig.\ref{fig:regimes_minimal}. The first relates to how the total population decreases linearly with decreasing $\kappa$ while the other relates to how the total population is pinned to $\Sigma_n = 1 - Z_n$. In this regime, we identify as regime $III$, the host population absorbs the increasing parasitic pressure by migrating to the complex state. In this regime, once $\Sigma_n$ is set by the relevant host quantities:
\begin{equation}
    H_1 = {\Sigma_n - \kappa \over a}
\end{equation}
The response of complexity to parasites, $dH_1/d\kappa = -1/a$, is set uniquely by how much the complex state gains in terms of infection avoidance: it does not depend on the replication cost of complexity $r$ nor on the rate of mutation $\epsilon$. The cost $r$ only enters through the plateau $\Sigma_n$ at which this response operates. Subsequently, when $\kappa$ becomes small enough and parasitic pressure is high enough, the system transitions to the fourth regime where the host population is fully complex. 

\subsection{Regime $IV$: fully complex}
When the parasitic pressure is strong enough, the host population is fully located in the complex state $H_1$. To evaluate this transition we search for conditions such that $H_0^* = 0$. 
\begin{equation}
    {dH_0 \over dt} = 0 \quad \to \quad  H_0^*=0; \qquad g(H_0) = 0
\end{equation}
With $Z = 1 - H_0 - H_1$ and $g(H_0) = (1-\epsilon)Z - (\delta_H + P)$ where $Z$ and $P$ are to be written as functions of $H_0$. 
\begin{align}
    H_1(H_0) &= {\kappa - H_0 \over 1 - a} \\
    Z(H_0) &= 1 - {\kappa \over 1-a} - {a \over 1-a}H_0
\end{align}
from $dP/dt = 0$. Then from $dH_1/dt = 0$ we have
\begin{align}
    P(H_0) = {(1-r)Z - \delta_H \over 1-a} + \epsilon Z {H_0 \over \kappa - H_0}
\end{align}
At $H_0^* = 0$ then we have $g(0) = (1 - \epsilon) \hat Z - \delta_H - \hat P$ where $\hat P = P(H_0 = 0)$ and similarly for $\hat Z$. Evaluating the Jacobian of the system at $H_0$ highlights how $g(0)$ is also the leading eigenvalue of the system $\lambda_{cpx} = g(0)$, hence the transition is also transcritical %
\begin{align}
    &H_0^* = 0 &\text{ is stable} \iff  \lambda_{cpx} < 0, \\
    &H_0^* > 0 &\text{ with } g(H_0^*) = 0 \iff \lambda_{cpx} > 0 .
\end{align}
Setting $\lambda_{cpx} < 0$ finds the region where the mixed state $H_0^* > 0$ is and the point where it flips sign marks the transition to full complexity. Rewriting it in terms of $\kappa$ leads to
\begin{equation}
    \kappa_{cpx} = (1-a) \left[ {a(1-\epsilon - \delta_H) - (r - \epsilon) \over a(1 - \epsilon) - (r - \epsilon)} \right]
\end{equation}
When $\kappa < \kappa_{cpx}$ then $H_0^* = 0$ and $\Sigma^* = H_1^*$: the host population is fully complex. As $\kappa \to 0$, parasites are very efficient: either their death rate is negligible $\delta_P \to 0$ or their burst rate is very high $\beta \to \infty$. In this scenario, there is a minimum shielding coefficient $a_{cpx}$ that complex hosts have to achieve for the entire host population to abruptly transition to complexity. In this region, the width of the $III$ regime is negligible (Fig.\ref{fig:fig3})
\begin{align}
    a_{cpx} = r {1 - \epsilon / r \over 1 - \epsilon - \delta_H}
\end{align}
And for this minimum shielding to be less than the replication cost, that is for $a_{cpx}/r < 1$ one needs to have that 
\begin{equation}
    {\epsilon \over r} > \epsilon + \delta_H
\end{equation}
the parasite free mutation-selection balance has to be greater than the total outward flux parameters of simple hosts $\epsilon + \delta_H$. Under this condition, the eco-evolutionary loop settles in the complex state even if the shielding granted by complexity is less than its cost.

\section{Distribution of complexity}

\begin{figure*}
    \centering
    \includegraphics[width=\linewidth]{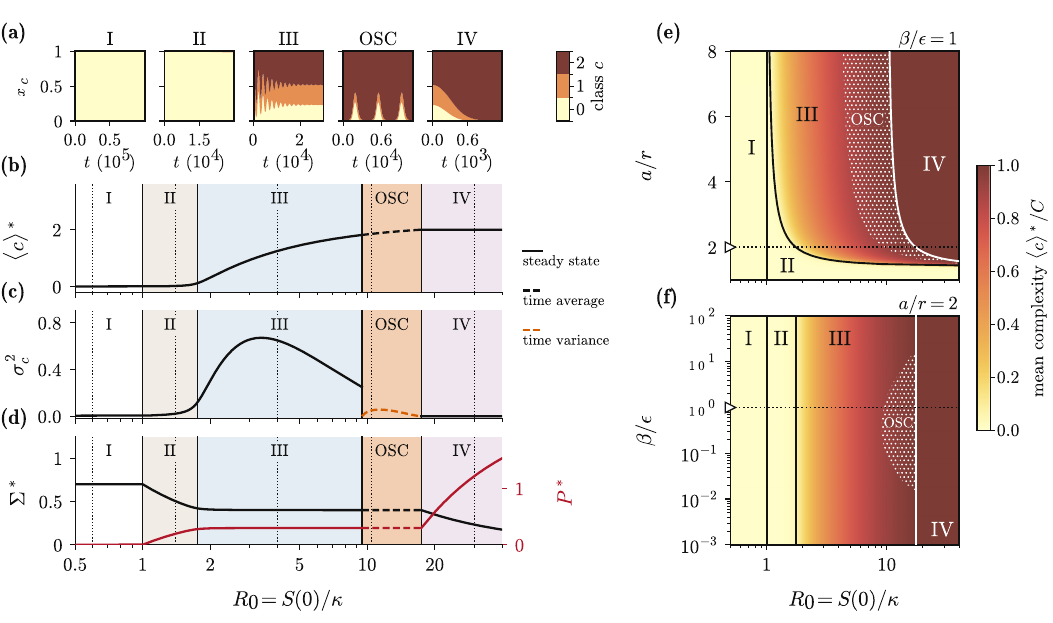}
    \caption{\textbf{Regimes and oscillations of the complexity distribution with three classes ($C=2$).}
    \textbf{(a)} Class composition $x_c(t)$ of one ODE run per regime, each started from the parasite-free population with a small parasite seed. The $R_0$ of each run is marked by a dotted line in (b)--(d). In I and II almost all hosts stay simple. In III the population settles, through damped oscillations, onto a mixed distribution. In OSC it reaches a limit cycle in which most hosts sit at the ceiling and simple hosts return in periodic bursts (last three periods shown). In IV it piles up at $c=C$.
    \textbf{(b)} Mean complexity $\langle c \rangle^*$, \textbf{(c)} variance $\sigma_c^2$ and \textbf{(d)} total hosts $\Sigma^*$ (left axis) and parasites $P^*$ (right axis) against parasite reproductive number $R_0$. Solid: stable steady state. Dashed: averages over the limit cycle in OSC; in (c), the time variance of $\langle c \rangle(t)$ along the cycle. The cycle averages continue the regime III branches up to pile-up, and the variance peaks inside III before vanishing at $c=C$.
    \textbf{(e)} Mean complexity $\langle c \rangle^*/C$ in the $(R_0, a/r)$ plane at $\beta/\epsilon = 1$. White lines: regime boundaries ($R_0 = 1$, II--III, pile-up). White pattern: oscillating region. Arrow and dotted line: the slice $a/r = 2$ of (a)--(d).
    \textbf{(f)} Oscillating region in the $(R_0, \beta/\epsilon)$ plane at $a/r = 2$ (hatched), found numerically from the eigenvalues of the full Jacobian at the steady state (SM, Sec.~\ref{sm:hopf}). At fixed $R_0$, $\beta/\epsilon$ sets how fast parasites turn over relative to mutation. Arrow: $\beta/\epsilon = 1$ of (a)--(e).
    $C = 2$, $a = 0.45$, $r = a/2$, $\epsilon = 10^{-3}$, $\delta_H = 0.3$.}
    \label{fig:fig4}
\end{figure*}

A binary model can tell us \textit{whether} parasites make hosts complex, but not \textit{how complex} they become, nor how diverse the population is along the way. To answer this we now let hosts occupy integer complexity classes $c = 0, \dots, C$ up to some complexity ceiling $C$. Each new class linearly adds the same replication cost $r$ and the same infection shielding $a$ (Eqs.~\ref{eq:rhoc}) and the minimal model is recovered at $C=1$. Replication and infection rates linearly decrease in $c$. 
\begin{equation}
    \rho_c = 1 - rc, \qquad \alpha_c = 1 - ac, \qquad c = 0, \dots, C,
    \label{eq:rhoc}
\end{equation}
We set the complexity ceiling $C$ to $C \le \lfloor \min(1/r, 1/a) \rfloor$ so that all rates stay positive. The dynamics are
\begin{align}
    \  {dH_0 \over dt} &= H_0\left[(1-\epsilon)Z - P - \delta_H\right]
    \label{eq:host_0}\\
      {dH_c \over dt} &= H_c\left[(\rho_c - \epsilon)Z - \alpha_c P - \delta_H\right] + \epsilon Z H_{c-1}
    \label{eq:host_c}\\
      {dH_C \over dt} &= H_C\left[\rho_C Z - \alpha_C P - \delta_H\right] + \epsilon Z H_{C-1}
    \label{eq:host_C}\\
      {dP \over dt} &= P\left[\beta \sum_{c=0}^{C} \alpha_c H_c - \delta_P\right]
    \label{eq:parasite_c}
\end{align}
where $\Sigma = \sum_{c=0}^{C} H_c$ is the total host population and $Z = 1 - \Sigma$ the free resources. The bottom class $H_0$ receives no complexification flux from below, and the top class $H_C$ loses none upward. 

When $H_0 > 0$, its steady state fixes the host decay in terms of resources and parasites, $\delta_H = (1-\epsilon)Z - P$. Substituting into Eq.~\eqref{eq:host_c}, the steady state at some complexity level $c$ relates it to the level below $c-1$ as
\begin{equation}
    c\,s\,H_c = \epsilon H_{c-1}, \qquad 0 < c < C,
    \label{eq:bulk_balance}
\end{equation}
with $s = r - aP/Z$ the same net cost of complexity as in Eq.~\eqref{eq:s_cpx_cost}. The top class has no outflow, and Eq.~\eqref{eq:host_C} gives instead
\begin{equation}
    (C s - \epsilon)\,H_C = \epsilon H_{C-1}.
    \label{eq:top_balance}
\end{equation}
Iterating Eqs.~\eqref{eq:bulk_balance} and \eqref{eq:top_balance} down to $H_0$, the complexity fractions $x_c = H_c/\Sigma$ follow a Poisson distribution truncated at the ceiling,
\begin{align}
    x_c^* &= x_0^*\,\frac{\lambda^c}{c!}, \qquad c < C,
    \label{eq:xc}\\
    x_C^* &= x_0^*\,\frac{\lambda^C}{C!}\,\frac{C}{C-\lambda},
    \label{eq:xC}
\end{align}
with
\begin{equation}
    \lambda = \frac{\epsilon}{s} = \frac{\epsilon}{r - aP/Z}
    \label{eq:lambda}
\end{equation}
and $x_0^*$ fixed by normalization,
\begin{equation}
    \frac{1}{x_0^*} = \sum_{c=0}^{C-1} \frac{\lambda^c}{c!} + \frac{\lambda^C}{(C-1)!\,(C-\lambda)}.
    \label{eq:x0norm}
\end{equation}
The bulk classes are Poisson distributed and whole distribution depends on resources and parasites only through the single scale $\lambda$, which is the complex fraction of Eq.~\eqref{eq:mt-x1fixed} generalized to many classes: for $C = 1$, Eqs.~\eqref{eq:xc}--\eqref{eq:x0norm} give back $x_1^* = \epsilon/s$. Without parasites $s = r$ and $\lambda^\circ = \epsilon/r$, the classical mutation-selection balance. Parasites lower the net cost $s$, and so stretch the distribution towards higher complexity.

Summing Eqs.~\eqref{eq:bulk_balance} and \eqref{eq:top_balance} over all classes gives the first two moments in closed form (SM, Sec.~\ref{sm:distro}),
\begin{equation}
    \langle c \rangle = \lambda, \qquad \sigma_c^2 = \lambda\,(1 - x_C^*).
    \label{eq:moments}
\end{equation}
When $\langle c \rangle < C$ the ceiling $C$ collects the tail that would have spilled above $C$, keeping the average Poisson like, however it removes variance in proportion to the fraction of hosts sitting at $C$. As $\lambda \to C^-$, $x_C^* \to 1$ and $\sigma_c^2 \to 0$. For $\lambda \ge C$ the only steady state is the fully piled-up one, $x_C^* = 1$, the many-class counterpart of $x_1^* = 1$ for $s < \epsilon$ in Eq.~\eqref{eq:mt-x1fixed} and the distribution stops being a truncated Poisson and it is just one-state with full density. 

So far $\lambda$ depends on resources and parasites, which are themselves dynamical. Since $\rho_c$ and $\alpha_c$ are linear in $c$, parasites see the hosts only through their total density $\Sigma$ and mean complexity as $S = \Sigma(1 - a\langle c \rangle)$. The steady state of $H_0$, the mean $\langle c \rangle = \lambda = \epsilon/s$ and the parasite condition $S^* = \kappa$ are then exactly the three conditions of the minimal model with $x_1$ replaced by $\langle c \rangle$ (SM, Sec.~\ref{sm:distro}), and the ceiling $C$ does not appear in them. The regime structure of Sec.~\ref{sec:coremodel} therefore carries over to any number of classes (Fig.~\ref{fig:fig4}b--e). Parasites invade at $R_0 = 1$ and deplete the hosts in regime II. Above $R_0^\dagger = S(0)/\Sigma_n$, host density and parasite load are pinned at $\Sigma_n$ and $P_n$, and the mean complexity absorbs the increasing parasitic pressure,
\begin{equation}
    \langle c \rangle^* = \frac{1}{a}\left(1 - \frac{\kappa}{\Sigma_n}\right),
    \label{eq:lever_c}
\end{equation}
until the population piles up at the ceiling at $\kappa \simeq (1 - aC)\,\Sigma_n$ (regime IV), through a transcritical bifurcation at $\lambda = C$. As in the minimal model, the total complexity $\Sigma_n\langle c \rangle^* = (\Sigma_n - \kappa)/a$ responds to parasites at a rate $-1/a$ set by the shielding alone; the cost enters only through $\Sigma_n$, which the mean divides by. What the extra classes add is the shape of the distribution: the variance first grows with $\langle c \rangle$ in regime III and then falls to zero as hosts accumulate at $C$ (Fig.~\ref{fig:fig4}c). They also make oscillations possible, as we show next.

\begin{figure}
    \centering
    \includegraphics[width=\linewidth]{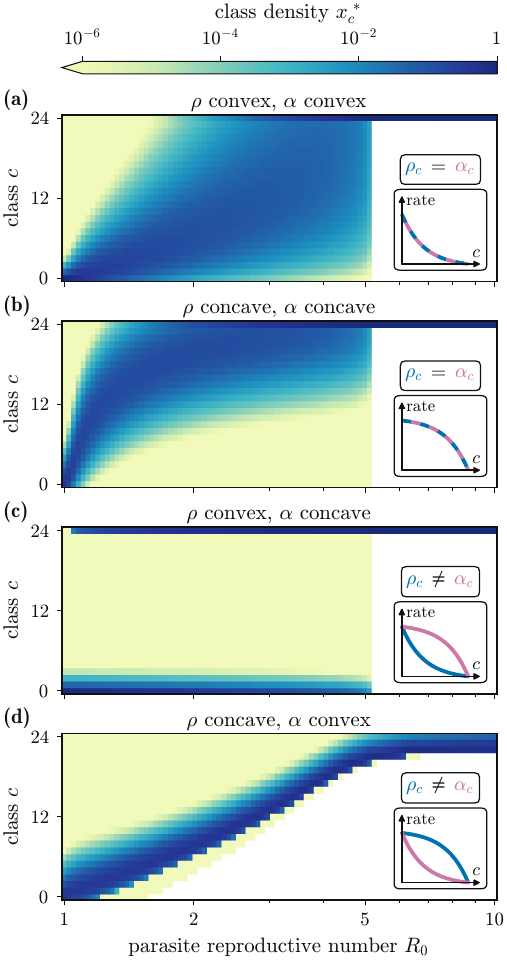}
    \caption{\textbf{Curvature of the cost and infection schedules shapes the complexity distribution.}
    Stationary class densities $x_c^*$ (colour, log scale) against parasite reproductive number $R_0$ on a ladder of $C+1 = 25$ classes, for replication and infection rates bent with the family of SM, Sec.~\ref{sm:shapes} (insets: $\rho_c$ in blue, $\alpha_c$ in pink). Total cost and total shielding are the same in all panels.
    \textbf{(a)} Both convex and \textbf{(b)} both concave: one broad mode that moves up with $R_0$, lower for convex and higher for concave schedules.
    \textbf{(c)} Convex $\rho_c$, concave $\alpha_c$: intermediate classes pay the cost before the shielding, and the population splits into a simple and a maximally complex mode with empty classes in between.
    \textbf{(d)} Concave $\rho_c$, convex $\alpha_c$: a narrow packet climbs the ladder with $R_0$.
    White: empty classes ($x_c^* = 0$), below the packet in (d) and below the ceiling once the population has piled up at $C$.
    $|z_\rho| = |z_\alpha| = 3$, $\epsilon = 10^{-3}$, $\delta_H = 0.1$.}
    \label{fig:fig5}
\end{figure}

\subsection{Oscillations}
The steady states are not always stable. Already when $C \geq 2$, there exists a region in parameter space where the mixed equilibrium loses stability through a Hopf bifurcation, in a $R_0$ window between regime $III$ and the fully complex regime $IV$, labeled OSC in Fig.\ref{fig:fig4}. In this oscillating regime, most hosts sit at maximum complexity with periodic bursts where fast and more susceptible replicators return (Fig.\ref{fig:fig4}a). We do not observe Hopf bifurcations in the minimal model ($C = 1$), and they appear only when the distribution presses against $C$ before pile-up. For oscillations to appear, parasites need to have burst rates comparable to the host complexification rates, around $\beta \sim \epsilon$ (Fig.\ref{fig:fig4}f). When considering time-averaged quantities in the oscillating region we observe mean complexity, host density and parasite load continue the steady state values of regime $III$ up until pile-up $IV$ (dashed lines in Fig.\ref{fig:fig4}bd), while temporal variance stays generally small (Fig.\ref{fig:fig4}c). Real parasites, however, are expected to release tens of offspring per infection \cite{Parada2006-bs}, so that for small complexification rates $\epsilon \ll \beta$ we expect oscillations to be in an unrealistic parameter region. With $\epsilon = 10^{-3}$, $\beta \sim 10$ already gives $\beta/\epsilon \sim 10^4$. In that range the coexistence state is stable: across the ladders we tested ($C = 2$ to $10$), no oscillations remain for $\beta/\epsilon \gtrsim 10^2$. We therefore regard the oscillations as a dynamical possibility of the model rather than a biologically relevant regime. We locate their boundaries numerically, from the eigenvalues of the full Jacobian at the steady state (SM, Sec.~\ref{sm:hopf}), and do not pursue an analytical characterization.

\subsection{Nonlinear replication and infection rates}
So far each new class costs the same $r$ in replication rate and grants the same $a$ in immunity \eqref{eq:rhoc}, but nothing requires these costs to be linear and in real system may be very complicated functions. Here we highlight the importance that these schedules have in determining the resulting steady state distribution of complexity by studying nonlinear $\rho_c$ and $\alpha_c$ schedules, which can generally be convex of concave with respect to increasing complexity. We bend schedules using a one parameter functional family that keeps both the values at $c=0$ and $c=C$ fixed, either convexly with most of the change in the first classes or concavely with most of it near the ceiling. Figure \ref{fig:fig5} shows the stationary distribution against $R_0$ for four possible curvature combinations. When $\rho_c$ and $\alpha_c$ bend the same way (Fig.\ref{fig:fig5}ab), the picture of the linear model survives: a single broad mode that moves up with $R_0$, sitting to lower average values for convex schedules and higher for concave ones. When they bend in opposite ways the resulting steady state distribution changes qualitatively. With convex $\rho_c$ and concave $\alpha_c$ (Fig.\ref{fig:fig5}c) the population splits into two modes, one at $c \simeq 0$ and the other at the ceiling $C$, with classes in between essentially empty over the whole coexistence range. Here, increasing $R_0$ only moves weight from the simple mode to the complex mode, mirroring dimorphism of fully susceptible and fully resistant hosts that adaptive-dynamics models predict \cite{Boots1999-pb}. With concave $\rho_c$ and convex $\alpha_c$ (Fig.\ref{fig:fig5}d) the first classes buy most of the shielding at little cost and the distribution narrows into a sharp packet, with very narrow variance, climbing towards more complex classes as $R_0$ increases. 

With the same model, we recover different unimodal distributions and bimodal distributions, only depending on how the cost and protection are distributed among the classes, highlighting the functional shape of the schedules $\rho_c$ and $\alpha_c$ as the main knobs that set the resulting distribution of complexity.

\section{Discussion}

Why does evolution produce complex living systems when
replication itself favours simplicity? One possible answer
is that evolving systems generate their own selective
pressures towards complexity. Parasites provide a particularly
compelling example of such an endogenous evolutionary force.
Their emergence appears to be a recurrent, perhaps
universal, feature of evolving systems, from molecular
replicators to artificial life \cite{sole2024fundamental}.
In particular, previous work on Turing parasites has shown
how parasitic interactions can expand the computational
landscape of digital life beyond the domain of simple
self-replicators \cite{seoane2023turing}. Our results provide
a complementary theoretical framework for understanding
how this evolutionary force can sustain costly complexity,
and how its magnitude depends on the ecological feedback
between hosts and parasites.

A central result of our study is the existence of two
qualitatively different responses to parasitic pressure
(Fig.~2). When parasites first invade, their main effect
is ecological: the host population declines while its
internal composition remains largely unchanged. Beyond
a critical level of parasite efficiency, however, a
different response emerges. Instead of further reducing
their abundance, hosts become increasingly complex.
Remarkably, within this regime and in the limit of weak
mutation, both host and parasite populations remain
constant. Increasing parasitic pressure is entirely
absorbed by increasing host complexity. This mechanism
becomes exhausted only when the population reaches its
maximum attainable complexity, beyond which further
increases in parasite efficiency lead to a renewed
decline in host abundance.

This transition from an ecological to an evolutionary
response reveals an important feedback: complexity
suppresses the very selective pressure that favours
its emergence. As hosts become more complex, they
reduce the opportunities for parasite proliferation,
thereby regulating their own evolutionary environment.
The resulting level of complexity is thus an emergent
property of the host--parasite interaction. An interesting
consequence is that similar parasite loads can conceal
very different evolutionary pressures and, accordingly,
very different levels of host complexity.

Perhaps the most counterintuitive result of our analysis
is that weak defenses can be stronger drivers of
complexity than highly efficient ones (Fig.~3). An
efficient defense reduces the impact of parasites with
relatively little additional machinery, thereby limiting
the need for further complexification. Less efficient
defenses require a greater accumulation of components
to achieve comparable protection. Within the intermediate
regime of our linear model, the rate at which total
complexity responds to parasitic pressure is determined
by the protection provided by each additional component,
independently of its replication cost or the rate at
which new components are acquired. There is, of course,
a limit to this effect: protection must be sufficient
to compensate for its cost. The greatest levels of
complexity can therefore emerge from relatively weak
defenses that are still worth maintaining. This suggests
that evolutionary complexification need not rely on
rare, highly effective innovations, but can instead
result from the accumulation of modest improvements.

The extension of our model to multiple complexity
classes reveals another important role of parasites:
they can promote both complexity and diversity.
Increasing parasitic pressure initially broadens the
distribution of complexity, allowing the population
to occupy regions of its phenotypic space that would
remain poorly represented under selection for replication
efficiency alone (Fig.~4). However, complexity and
diversity do not necessarily increase together. As the
population approaches its maximum attainable complexity,
diversity declines and eventually disappears. Intermediate
levels of parasitic pressure can thus provide particularly
favourable conditions for evolutionary diversification,
potentially expanding the repertoire of variants available
for subsequent innovation.

The structure of this diversity also depends on how the
costs and benefits of complexity are distributed along
evolutionary pathways (Fig.~5). When protection is acquired
gradually, populations can occupy a broad range of
intermediate complexity levels. By contrast, when
substantial protection is obtained only after several
costly components have been accumulated, intermediate
forms become strongly disfavoured. Under these conditions,
simple and fast replicators coexist with highly complex,
protected ones. The same overall cost and benefit of
complexity can thus give rise to qualitatively different
patterns of evolutionary organization.

Our approach deliberately avoids a detailed definition
of biological complexity, focusing instead on the
trade-off between replication efficiency and protection
against parasites. This abstraction allows us to identify
a general mechanism that might operate across very
different evolutionary systems, from primitive molecular
replicators to cellular organisms. Nevertheless, our
model assumes that additional components confer some
degree of protection, that complexity has an upper bound
and that mutations towards higher complexity are accessible.
Allowing for the loss of previously acquired components,
the evolution of parasite counter-defenses and more
realistic landscapes involving epistatic interactions
would provide natural extensions of this framework.

More generally, our results suggest a complementary
view of the evolutionary origins of complexity.
Complexity is often interpreted either as a response
to increasingly demanding environments or as the
accumulation of additional components under relaxed
selection. Here we identify a third possibility:
evolving systems can generate their own pressures
towards complexity. Neither an increasingly complex
external environment nor genetic drift is required.
Remarkably, a continuous evolutionary arms race is
not necessary either. The ecological feedback between
hosts and parasites is itself sufficient, under
appropriate conditions, to sustain costly complexity.

If parasitism is an inevitable consequence of the
organization of sufficiently rich replicating systems,
as suggested by studies of digital life and the
fundamental constraints underlying living organization
\cite{seoane2023turing,sole2024fundamental}, then the
selective pressure towards protective complexity
might be an equally fundamental feature of life.
In this sense, some of the complexity of living systems
might ultimately be rooted in one of their most
elementary properties: the ability to replicate and
the opportunity this creates for others to exploit it.

\section*{Code availability}
The code used to produce figures and numerically check the analytical results
and the model behavior is available at
\url{https://github.com/MarcoTuc/complexity-parasites}.

\begin{acknowledgments}
We thank the members of the Complex Systems Lab for useful discussions. RS was supported by an AGAUR 2025 SGR 2024 grant, a AEI-PID2023-152129NB-I00 grant, and the Santa Fe Institute. MT was supported by a PID2023-1 52129NB-I 00 grant. 
\end{acknowledgments}

\footnotesize
\bibliography{library}

\clearpage
\pdfximage{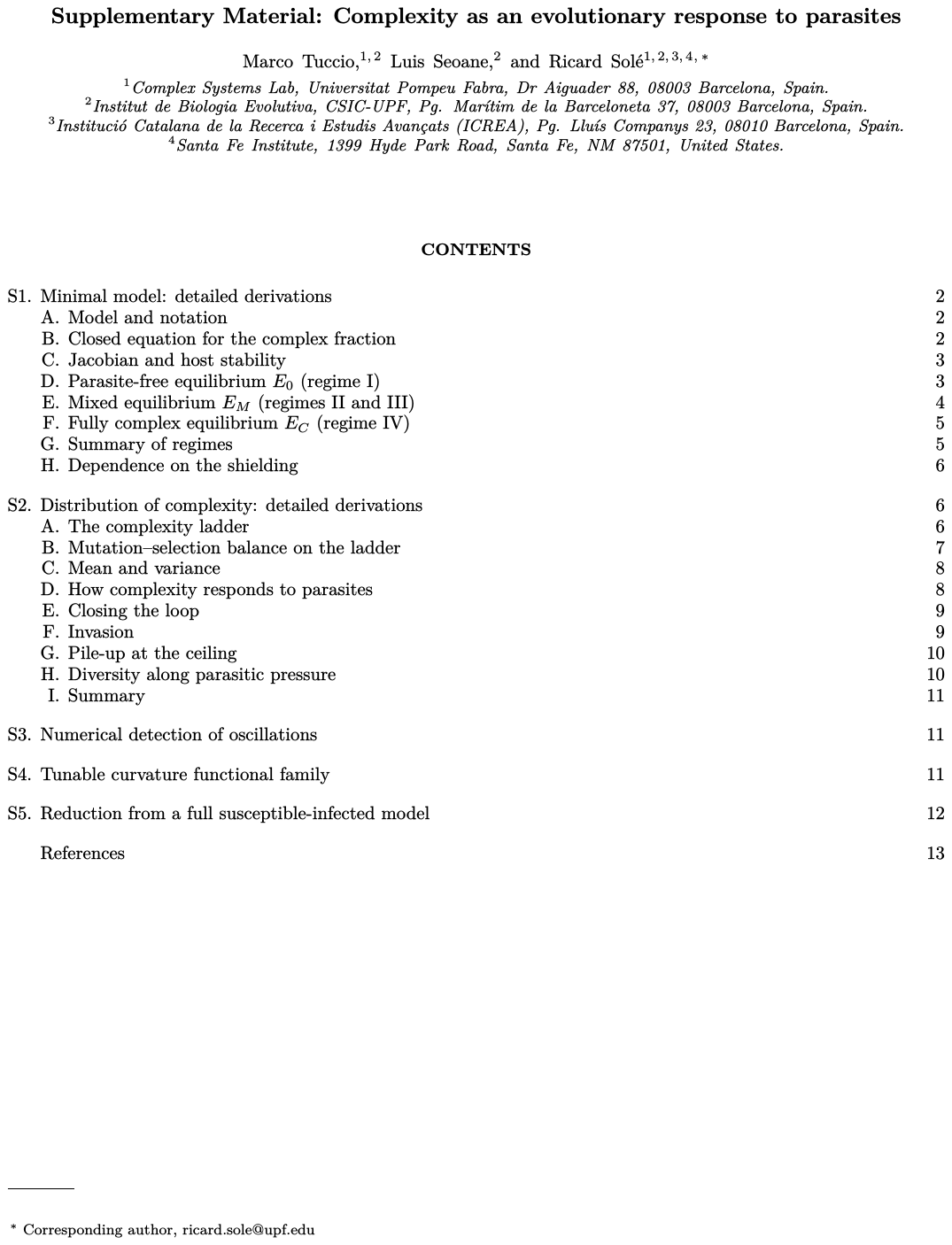}
\foreach \x in {1,...,\the\pdflastximagepages}{%
  \clearpage

\section*{Supplementary material}

# Supplementary Material: Complexity as an evolutionary response to parasites


Marco Tuccio,[1,2] Luis Seoane,[2] and Ricard Solé[1,2,3,4,*]

[1] *Complex Systems Lab, Universitat Pompeu Fabra, Dr Aiguader 88, 08003 Barcelona, Spain.*
[2] *Institut de Biologia Evolutiva, CSIC-UPF, Pg. Marítim de la Barceloneta 37, 08003 Barcelona, Spain.*
[3] *Institució Catalana de la Recerca i Estudis Avançats (ICREA), Pg. Lluís Companys 23, 08010 Barcelona, Spain.*
[4] *Santa Fe Institute, 1399 Hyde Park Road, Santa Fe, NM 87501, United States.*


## CONTENTS




[*] Corresponding author, ricard.sole@upf.edu

# S1. MINIMAL MODEL: DETAILED DERIVATIONS

In this section we derive every result of the minimal model in the main text.

## A. Model and notation

The minimal model is

$$\dot{H}_0 = H_0\left[(1-\epsilon)Z - P - \delta_H\right], \tag{S1}$$

$$\dot{H}_1 = H_1\left[(1-r)Z - (1-a)P - \delta_H\right] + \epsilon Z H_0, \tag{S2}$$

$$\dot{P} = P\left[\beta\left(H_0 + (1-a)H_1\right) - \delta_P\right], \tag{S3}$$

with total hosts $\Sigma = H_0 + H_1$, free resources $Z = 1 - \Sigma$ (carrying capacity $K = 1$) and complex fraction $x_1 = H_1/\Sigma$. We assume $0 < r < 1$, $0 < a < 1$, weak mutation $0 < \epsilon \ll r$, and $1 - \epsilon > \delta_H$ so that hosts persist without parasites. Three combinations appear throughout. The susceptible host density

$$S \equiv H_0 + (1-a)H_1 = \Sigma\,(1 - ax_1), \tag{S4}$$

the parasite proliferation threshold

$$\kappa \equiv \frac{\delta_P}{\beta}, \tag{S5}$$

so that Eq. (S3) reads $\dot{P} = \beta P\,(S - \kappa)$, and the per-capita growth rates of the two host classes, excluding the mutational flux,

$$f_0 = Z - P - \delta_H, \qquad f_1 = (1-r)Z - (1-a)P - \delta_H. \tag{S6}$$

Their difference is the net cost of complexity per unit of resource,

$$f_0 - f_1 = rZ - aP \equiv Z\,s, \qquad s \equiv r - a\,\frac{P}{Z}. \tag{S7}$$

In this notation $\dot{H}_0 = H_0(f_0 - \epsilon Z)$ and $\dot{H}_1 = H_1 f_1 + \epsilon Z H_0$.

## B. Closed equation for the complex fraction

The total population obeys

$$\dot{\Sigma} = \dot{H}_0 + \dot{H}_1 = H_0 f_0 + H_1 f_1 = \Sigma\,\bar{f}, \qquad \bar{f} \equiv (1-x_1)f_0 + x_1 f_1, \tag{S8}$$

because the mutational terms $-\epsilon Z H_0$ and $+\epsilon Z H_0$ cancel. Then

$$\begin{aligned}
\dot{x}_1 &= \frac{\dot{H}_1}{\Sigma} - x_1\frac{\dot{\Sigma}}{\Sigma} = x_1 f_1 + \epsilon Z(1-x_1) - x_1\bar{f} \\
&= x_1(1-x_1)(f_1 - f_0) + \epsilon Z(1-x_1) = (1-x_1)\left[\epsilon Z - (f_0 - f_1)\,x_1\right],
\end{aligned} \tag{S9}$$

and with Eq. (S7),

$$\boxed{\dot{x}_1 = Z\,(1-x_1)\,(\epsilon - s\,x_1).} \tag{S10}$$

It is closed in $x_1$ once $Z$ and $P$ are given, and it is Eq. (9) of the main text. At fixed $s$ it has two fixed points,

$$x_1^* = \frac{\epsilon}{s} \quad (s > \epsilon), \qquad x_1^* = 1. \tag{S11}$$

Their stability along $x_1$ follows from

$$\frac{\partial \dot{x}_1}{\partial x_1} = -Z\left[(\epsilon - sx_1) + s(1-x_1)\right], \tag{S12}$$

which equals $-Z(s-\epsilon)$ at $x_1^* = \epsilon/s$ and $-Z(\epsilon - s)$ at $x_1^* = 1$. The interior point is stable for $s > \epsilon$, the fully complex point for $s < \epsilon$, and the two exchange stability at $s = \epsilon$, where they coincide: a transcritical bifurcation in the net cost. Without parasites $s = r$ and $x_1^* = \epsilon/r$, the classical mutation–selection balance. Parasites lower $s$ and raise $x_1^*$.

## C. Jacobian and host stability

Ordering the state as $(H_0, H_1, P)$, the Jacobian of Eqs. (S1)–(S3) is

$$J = \begin{pmatrix} f_0 - \epsilon Z - (1-\epsilon)H_0 & -(1-\epsilon)H_0 & -H_0 \\ \epsilon Z - (1-r)H_1 - \epsilon H_0 & f_1 - (1-r)H_1 - \epsilon H_0 & -(1-a)H_1 \\ \beta P & \beta(1-a)P & \beta(S-\kappa) \end{pmatrix}. \tag{S13}$$

We call $J_{\text{host}}$ its upper-left $2 \times 2$ block. At any steady state with $H_0 > 0$ the host equations give

$$f_0 = \epsilon Z, \qquad f_1 = -\epsilon Z \, \frac{H_0}{H_1}. \tag{S14}$$

With $G \equiv (1-r)H_1 + \epsilon H_0 > 0$ the host block becomes

$$J_{\text{host}} = \begin{pmatrix} -(1-\epsilon)H_0 & -(1-\epsilon)H_0 \\ \epsilon Z - G & -\epsilon Z \, \dfrac{H_0}{H_1} - G \end{pmatrix}, \tag{S15}$$

so that

$$\operatorname{tr} J_{\text{host}} = -(1-\epsilon)H_0 - \epsilon Z \frac{H_0}{H_1} - G < 0, \tag{S16}$$

$$\det J_{\text{host}} = (1-\epsilon)H_0 \left[ \epsilon Z \frac{H_0}{H_1} + G + \epsilon Z - G \right] = \epsilon(1-\epsilon) \, Z \, \Sigma \, \frac{H_0}{H_1} > 0. \tag{S17}$$

At fixed parasite load, every host steady state with $H_0 > 0$ is therefore stable.

## D. Parasite-free equilibrium $E_0$ (regime I)

With $P = 0$, Eq. (S14) gives $f_0 = Z - \delta_H = \epsilon Z$, and Eq. (S11) with $s = r$ gives the complex fraction:

$$Z_I = \frac{\delta_H}{1-\epsilon}, \qquad \Sigma_I = 1 - \frac{\delta_H}{1-\epsilon}, \qquad x_{1,I} = \frac{\epsilon}{r}. \tag{S18}$$

The susceptible density at $E_0$ is

$$S_I \equiv S(0) = \Sigma_I \left( 1 - \epsilon \, \frac{a}{r} \right) = \left( 1 - \frac{\delta_H}{1-\epsilon} \right) \left( 1 - \epsilon \, \frac{a}{r} \right), \tag{S19}$$

which defines the parasite basic reproduction number $R_0 = S_I/\kappa$.

*a. Invasion is transcritical.* At $P = 0$ the last row of Eq. (S13) is $(0, 0, \beta(S_I - \kappa))$, so $J$ is block upper-triangular and its spectrum is that of $J_{\text{host}}$, which is stable (Sec. S1 C), together with

$$\lambda_P = \beta \, (S_I - \kappa). \tag{S20}$$

The parasite growth rate at $E_0$ is thus an exact eigenvalue of the full system, and $E_0$ is stable if and only if $\kappa > S_I$, that is $R_0 < 1$.

To see that the coexistence branch emerges from $E_0$ exactly where $\lambda_P$ changes sign, solve the host equations at a fixed parasite load $P$. From $f_0 = \epsilon Z$ and Eq. (S11),

$$Z(P) = \frac{\delta_H + P}{1-\epsilon}, \qquad \Sigma(P) = 1 - Z(P), \qquad u(P) \equiv x_1(P) = \frac{\epsilon Z}{rZ - aP}, \tag{S21}$$

and the susceptible density these hosts offer is $A(P) = \Sigma(P) \, [1 - a \, u(P)]$, with $A(0) = S_I$. Its derivative is

$$A'(P) = \underbrace{\Sigma' \, (1 - au)}_{\text{fewer hosts}} - \underbrace{a \, \Sigma \, u'}_{\text{more complex hosts}}, \qquad \Sigma' = -\frac{1}{1-\epsilon}, \qquad u' = \frac{\epsilon \, a \, \delta_H}{(1-\epsilon) \, (rZ - aP)^2}, \tag{S22}$$

where $u'$ uses $Z - PZ' = \delta_H/(1-\epsilon)$. Both terms are negative, so $A'(P) < 0$ wherever $s > 0$. Writing $\dot{P} = \beta P \, [A(P) - \kappa]$, a coexistence state solves $A(P^*) = \kappa$. Since $A$ decreases from $A(0) = S_I$, a solution with $P^* > 0$ exists if and only if $\kappa < S_I$. The two branches $P^* = 0$ and $P^* > 0$ meet at $\kappa = S_I$ and exchange stability there, so the invasion at $R_0 = 1$ is a transcritical bifurcation.

## E. Mixed equilibrium $E_M$ (regimes II and III)

With $H_0, H_1, P > 0$, the three steady-state conditions are

$$P = (1-\epsilon)Z - \delta_H, \qquad x_1 = \frac{\epsilon Z}{rZ - aP}, \qquad \Sigma\,(1 - ax_1) = \kappa. \tag{S23}$$

The first is $f_0 = \epsilon Z$: the parasite load grows with the free resources. The second is Eq. (S11), and the third is $S^* = \kappa$. Substituting the first into the denominator of the second,

$$rZ - aP = a\delta_H - [a(1-\epsilon) - r]\,Z = [a\delta_H - (a-r)Z] + a\epsilon Z. \tag{S24}$$

Multiplying the third condition by $rZ - aP$ and using $\Sigma\,[(rZ - aP) - a\epsilon Z] = \Sigma\,[a\delta_H - (a-r)Z]$ gives the exact relation

$$\boxed{(\Sigma - \kappa)\,[a\delta_H - (a-r)Z] = a\,\epsilon\,\kappa\,Z.} \tag{S25}$$

With $\Sigma = 1 - Z$ this is a quadratic in $Z$,

$$(a-r)Z^2 - [a\delta_H + (a-r)(1-\kappa) + a\epsilon\kappa]\,Z + (1-\kappa)\,a\delta_H = 0, \tag{S26}$$

whose physical root is the one with $P > 0$ and $s > \epsilon$, that is $0 < x_1 < 1$. This root gives the exact steady state (solid lines in main-text Fig. 2); $P$ and $x_1$ then follow from Eq. (S23).

*a. Two branches.* In the weak-mutation limit $\epsilon \to 0$ the right-hand side of Eq. (S25) vanishes, and the relation factorizes into two straight lines in the $(\kappa, Z)$ plane,

$$\Sigma^* = \kappa \qquad \text{or} \qquad Z^* = Z_n \equiv \frac{a\,\delta_H}{a-r} = \frac{\delta_H}{1 - r/a}. \tag{S27}$$

At finite $\epsilon$ the term $a\epsilon\kappa Z$ splits the crossing of the two lines into the two arms of a hyperbola: an imperfect transcritical bifurcation, with $\epsilon$ as the imperfection. Which line the system follows is fixed by positivity of the net cost. From Eq. (S24), $s > 0$ requires $Z < a\delta_H/[a(1-\epsilon) - r] \simeq Z_n$. For weak parasites, $\kappa$ close to $S_I$, hosts are abundant and $Z = 1 - \kappa < Z_n$: the system sits on $\Sigma = \kappa$. As $\kappa$ decreases, $Z = 1 - \kappa$ grows until it reaches $Z_n$, after which the system follows $Z = Z_n$. In the $\epsilon \to 0$ limit the switch happens where the lines cross, at $\kappa = \Sigma_n \equiv 1 - Z_n$.

*b. Regime II: parasites deplete hosts.* On the branch $\Sigma^* = \kappa$, to leading order in $\epsilon$,

$$\Sigma^* \simeq \kappa, \qquad P^* \simeq (1-\epsilon)(1-\kappa) - \delta_H, \qquad x_1^* \simeq \frac{\epsilon\,(1-\kappa)}{a\delta_H - (a-r)(1-\kappa)} = O(\epsilon). \tag{S28}$$

Complexity stays a mutational load. Stronger parasites (smaller $\kappa$) cut the host population, and the parasite load grows linearly with $1 - \kappa$. $P^* \geq 0$ requires $\kappa \leq \Sigma_I$, which is the invasion condition up to $O(\epsilon)$.

*c. Regime III: hosts escape into complexity.* On the branch $Z^* = Z_n$, to leading order in $\epsilon$,

$$\Sigma^* = \Sigma_n = 1 - \frac{a\delta_H}{a-r}, \qquad P^* = P_n = Z_n - \delta_H = \frac{r\,\delta_H}{a-r}, \qquad \frac{P_n}{Z_n} = \frac{r}{a}. \tag{S29}$$

Host density and parasite load are pinned and no longer depend on $\kappa$. The last identity says that $s = r - aP/Z$ vanishes at leading order: the parasite load sits exactly where complexity stops being costly. The residual $s = \epsilon/x_1^* = O(\epsilon)$ is what keeps $x_1^*$ finite. The complex fraction is then fixed by $S^* = \kappa$ alone,

$$\Sigma_n(1 - ax_1^*) = \kappa \quad \Longrightarrow \quad \boxed{H_1^* = \frac{\Sigma_n - \kappa}{a}, \qquad x_1^* = \frac{1}{a}\left(1 - \frac{\kappa}{\Sigma_n}\right).} \tag{S30}$$

Every further increase in parasite efficiency is absorbed by moving hosts into the complex class, at a rate $dH_1^*/d\kappa = -1/a$ set by the shielding alone. Neither $\epsilon$ nor $r$ enters this response. The cost $r$ only sets the plateau $\Sigma_n$ at which the response operates. Since $\kappa = S_I/R_0$, the complex fraction is linear in $\kappa$, i.e. in $1/R_0$. Regime III exists only if $\Sigma_n > 0$, that is

$$\frac{a}{r} > \frac{1}{1 - \delta_H} \qquad (\epsilon \to 0). \tag{S31}$$

*d. Threshold between II and III.* The lines cross at $\kappa = \Sigma_n$, i.e.

$$R_0^\dagger = \frac{S_I}{\Sigma_n} \simeq \frac{1-\delta_H}{\Sigma_n} \qquad (\epsilon \to 0). \tag{S32}$$

At finite $\epsilon$ the crossover is smooth, with width set by $\epsilon$, as given by Eq. (S26).

## F. Fully complex equilibrium $E_C$ (regime IV)

With $H_0 = 0$, $\dot{P} = 0$ gives $(1-a)H_1 = \kappa$ and $\dot{H}_1 = 0$ gives $f_1 = 0$:

$$\hat{\Sigma} = \hat{H}_1 = \frac{\kappa}{1-a}, \qquad \hat{Z} = 1 - \frac{\kappa}{1-a}, \qquad \hat{P} = \frac{(1-r)\hat{Z} - \delta_H}{1-a}. \tag{S33}$$

Once complexity saturates, the host density falls as $\kappa \propto 1/R_0$ again.

*a. Stability and the transition to full complexity.* At $H_0 = 0$ the first row of Eq. (S13) is $(g(0), 0, 0)$ with

$$g(0) \equiv \left.\frac{\dot{H}_0}{H_0}\right|_{H_0=0} = (1-\epsilon)\hat{Z} - \delta_H - \hat{P}, \tag{S34}$$

the growth rate of a rare simple host in a fully complex population. $J$ is block lower-triangular, and its spectrum is $\lambda_{\text{cpx}} \equiv g(0)$ together with that of the $(H_1, P)$ block,

$$J_{H_1P} = \begin{pmatrix} -(1-r)\hat{H}_1 & -(1-a)\hat{H}_1 \\ \beta(1-a)\hat{P} & 0 \end{pmatrix}, \qquad \text{tr} = -(1-r)\hat{H}_1 < 0, \quad \det = \beta(1-a)^2\hat{H}_1\hat{P} > 0, \tag{S35}$$

which is always stable when $\hat{P} > 0$. $E_C$ is therefore stable if and only if $\lambda_{\text{cpx}} < 0$. Inserting Eq. (S33),

$$\begin{aligned} (1-a)\,\lambda_{\text{cpx}} &= \hat{Z}\,[(1-a)(1-\epsilon) - (1-r)] + a\delta_H \\ &= a\delta_H - \hat{Z}\,[a(1-\epsilon) - (r-\epsilon)]\,. \end{aligned} \tag{S36}$$

For $a(1-\epsilon) > r - \epsilon$, $\lambda_{\text{cpx}} < 0$ is equivalent to $\hat{Z} > a\delta_H/[a(1-\epsilon) - (r-\epsilon)]$, and with $\hat{Z} = 1 - \kappa/(1-a)$,

$$\boxed{\kappa < \kappa_{\text{cpx}} = (1-a)\,\frac{a(1-\epsilon-\delta_H) - (r-\epsilon)}{a(1-\epsilon) - (r-\epsilon)}} \tag{S37}$$

The simple class dies out through a second transcritical bifurcation, where $\lambda_{\text{cpx}}$ changes sign. It occurs at

$$R_0^\ddagger = \frac{S_I}{\kappa_{\text{cpx}}} \simeq \frac{1-\delta_H}{(1-a)\,\Sigma_n} \qquad (\epsilon \to 0), \tag{S38}$$

since $\kappa_{\text{cpx}} \to (1-a)\Sigma_n$ as $\epsilon \to 0$. This is consistent with regime III: Eq. (S30) reaches $x_1^* = 1$ exactly at $\kappa = (1-a)\Sigma_n$.

*b. Minimum shielding.* For very efficient parasites, $\kappa \to 0$ ($\delta_P \to 0$ or $\beta \to \infty$), the fully complex state is reachable only if $\kappa_{\text{cpx}} > 0$, i.e.

$$\frac{a}{r} > \frac{a_{\text{cpx}}}{r} = \frac{1-\epsilon/r}{1-\epsilon-\delta_H}, \tag{S39}$$

which reduces to Eq. (S31) as $\epsilon \to 0$. The minimum shielding can be smaller than the cost, $a_{\text{cpx}} < r$, only if $\epsilon/r > \epsilon + \delta_H$. In the weak-mutation regime this fails for any appreciable host turnover $\delta_H$, so in practice full complexity requires $a > r$.

## G. Summary of regimes

| Regime | Range | Hosts and parasites | Complex fraction |
|---|---|---|---|
| I | $R_0 < 1$ | $\Sigma_I$, $P = 0$ | $\epsilon/r$ |
| II | $1 < R_0 < R_0^\dagger$ | $\Sigma \simeq \kappa$, $P \simeq 1 - \kappa - \delta_H$ | $O(\epsilon)$ |
| III | $R_0^\dagger < R_0 < R_0^\ddagger$ | $\Sigma_n$, $P_n$ (pinned) | $(1 - \kappa/\Sigma_n)/a$ |
| IV | $R_0 > R_0^\ddagger$ | $\kappa/(1-a)$, $\hat{P}$ | 1 |

Here $R_0 = S_I/\kappa$, $R_0^\dagger = S_I/\Sigma_n$, $R_0^\ddagger = S_I/\kappa_{\mathrm{cpx}}$, $\Sigma_n = 1 - a\delta_H/(a-r)$ and $P_n = r\delta_H/(a-r)$; the entries for II and III are the $\epsilon \to 0$ limits. The exact steady state at any $R_0$ is the physical root of Eq. (S26) in regimes II and III, and Eq. (S33) in regime IV.

### H. Dependence on the shielding

At fixed parasite efficiency $R_0$, Eq. (S30) gives the complex fraction in regime III as a function of the shielding. To leading order in $\epsilon$, $S_I = 1 - \delta_H$ does not depend on $a$, so $\kappa = (1-\delta_H)/R_0$ is fixed while $a$ varies, and

$$x_1^*(a) = \frac{1}{a}\left(1 - \frac{\kappa}{\Sigma_n(a)}\right), \qquad \Sigma_n(a) = 1 - \frac{a\delta_H}{a-r}. \tag{S40}$$

For strong shielding $\Sigma_n \to 1 - \delta_H$ and $x_1^* \simeq (1 - 1/R_0)/a$: complexity grows as $1/a$ towards weaker defenses. This growth is capped because $\Sigma_n$ collapses as $a/r$ decreases towards $1/(1-\delta_H)$ [Eq. (S31)], and the factor $1 - \kappa/\Sigma_n$ turns negative before that. In between, $x_1^*$ has a single maximum. Setting $dx_1^*/da = 0$ and writing $q = a/r$ gives

$$(1-\delta_H)(1-\delta_H-\kappa)\,q^2 - 2(1-\delta_H)(1-\kappa)\,q + (1-\kappa) = 0, \tag{S41}$$

whose discriminant is $4(1-\delta_H)(1-\kappa)\,\delta_H\kappa$. The root above the existence threshold is

$$\boxed{\left(\frac{a}{r}\right)_{\max} = \frac{1}{(1-\delta_H)\left[1 - \sqrt{\dfrac{\delta_H\,\kappa}{(1-\delta_H)(1-\kappa)}}\right]} = \frac{1}{(1-\delta_H)\left[1 - \sqrt{\dfrac{\delta_H}{R_0 - 1 + \delta_H}}\right]}.} \tag{S42}$$

The maximum exists for every $R_0 > 1$ and approaches the existence threshold $1/(1-\delta_H)$ from above as $R_0 \to \infty$. The most complexity is produced by the weakest shielding that still sustains regime III, and the margin above that threshold closes as parasites become more efficient. Eq. (S42) is the dotted line of maximal $x_1^*$ in main-text Fig. 3(a).

## S2. DISTRIBUTION OF COMPLEXITY: DETAILED DERIVATIONS

This section supports Sec. III of the main text (“Distribution of complexity”), in the same order. We first solve the host distribution at given resources and parasites (Secs. S2 A–S2 C). This is the result stated in the main text: a truncated Poisson distribution with mean $\lambda$ and variance $\lambda(1 - x_C^*)$. We then ask how $\lambda$ responds to parasites (Sec. S2 D), and close the loop by letting parasites and resources reach their own steady state (Secs. S2 E–S2 G). The main message of the second part is that with linear schedules the many-class model is the minimal model of Sec. S1 in disguise. The complex fraction $x_1$ becomes the mean complexity $\langle c \rangle$, and the saturation $x_1 = 1$ becomes the ceiling $\langle c \rangle = C$. What the extra classes add is the shape of the distribution (Sec. S2 H).

### A. The complexity ladder

Hosts occupy classes $c = 0, \ldots, C$ with

$$\rho_c = 1 - rc, \qquad \alpha_c = 1 - ac, \tag{S43}$$

and the dynamics of the main text,

$$\dot{H}_0 = H_0\left[(1-\epsilon)Z - P - \delta_H\right], \tag{S44}$$

$$\dot{H}_c = H_c\left[(\rho_c - \epsilon)Z - \alpha_c P - \delta_H\right] + \epsilon Z H_{c-1}, \qquad 0 < c < C, \tag{S45}$$

$$\dot{H}_C = H_C\left[\rho_C Z - \alpha_C P - \delta_H\right] + \epsilon Z H_{C-1}, \tag{S46}$$

$$\dot{P} = \beta P\left[\sum_{c=0}^{C} \alpha_c H_c - \kappa\right], \tag{S47}$$

with $\Sigma = \sum_c H_c$, $Z = 1 - \Sigma$ and $\kappa = \delta_P/\beta$. Mutation moves hosts one class up, at a rate $\epsilon Z$ proportional to replication. The bottom class receives nothing from below, and the top class loses nothing above. The minimal model is $C = 1$.

a. *Every step costs the same.* The per-capita growth rate of class $c$, without mutation, is

$$f_c \equiv \rho_c Z - \alpha_c P - \delta_H = \underbrace{(Z - P - \delta_H)}_{f_0} - c\,\underbrace{(rZ - aP)}_{Zs} = f_0 - c\,Zs, \tag{S48}$$

with $s = r - aP/Z$ the net cost of complexity of Eq. (S7). Each step up the ladder costs $rZ$ in replication and saves $aP$ in infections, whatever the starting class. This is what makes the model solvable: the whole ladder feels parasites and resources through the single number $s$.

b. *Size and shape.* Writing $x_c = H_c/\Sigma$, with mean $\langle c \rangle = \sum_c c\,x_c$ and variance $\sigma_c^2$, the mutation terms cancel in the sum over classes, $\sum_{c \geq 1} H_{c-1} - \sum_{c<C} H_c = 0$, and

$$\dot{\Sigma} = \Sigma\,\bar{f}, \qquad \bar{f} = \sum_c x_c f_c = f_0 - Zs\,\langle c \rangle. \tag{S49}$$

Using $f_c - \bar{f} = -Zs\,(c - \langle c \rangle)$, the shape obeys

$$\dot{x}_c = Z \left[ \underbrace{-s\,(c - \langle c \rangle)\,x_c}_{\text{selection}} + \underbrace{\epsilon\,(x_{c-1}[c \geq 1] - x_c[c < C])}_{\text{mutation}} \right], \tag{S50}$$

where the bracket $[\cdot]$ equals 1 when its condition holds and 0 otherwise. For $C = 1$ this is Eq. (S10). Classes above the mean are penalized when $s > 0$ and favoured when $s < 0$, in proportion to their distance from the mean.

## B. Mutation–selection balance on the ladder

Take $Z$ and $P$ as given and look for the steady shape. With $H_0 > 0$, Eq. (S44) gives $f_0 = \epsilon Z$. Then $(\rho_c - \epsilon)Z - \alpha_c P - \delta_H = f_c - \epsilon Z = -c\,Zs$, and Eqs. (S45)–(S46) at steady state become

$$c\,s\,H_c = \epsilon\,H_{c-1}, \qquad 0 < c < C, \tag{S51}$$

$$(Cs - \epsilon)\,H_C = \epsilon\,H_{C-1}. \tag{S52}$$

The left-hand side is what class $c$ loses to selection, a toll $s$ per step times its $c$ steps. The right-hand side is what it receives by mutation from the class below. The top class differs only because it does not lose hosts to mutation. Defining

$$\lambda \equiv \frac{\epsilon}{s} = \frac{\epsilon}{r - aP/Z}, \tag{S53}$$

the ratio of the push up (mutation) to the pull down (net cost), Eq. (S51) gives $H_c = (\lambda/c)\,H_{c-1}$, and iterating from the bottom,

$$H_c = H_0\,\frac{\lambda^c}{c!}, \qquad 0 \leq c < C. \tag{S54}$$

Eq. (S52) gives $H_C = H_{C-1}\,\lambda/(C - \lambda)$. Normalizing by $\Sigma$,

$$x_c^* = x_0^*\,\frac{\lambda^c}{c!} \quad (c < C), \qquad x_C^* = x_0^*\,\frac{\lambda^C}{C!}\,\frac{C}{C - \lambda}, \qquad \frac{1}{x_0^*} = \sum_{c=0}^{C-1} \frac{\lambda^c}{c!} + \frac{\lambda^C}{(C-1)!\,(C - \lambda)}. \tag{S55}$$

All weights are positive only for $\lambda < C$. For $\lambda \geq C$ the population piles up at the ceiling (Sec. S2 G).

a. *The uncapped limit.* If the ceiling is far above the bulk of the distribution, $C \gg \lambda$, the last term in Eq. (S55) is negligible, $1/x_0^* \to e^\lambda$, and

$$x_c^* = e^{-\lambda}\,\frac{\lambda^c}{c!}, \tag{S56}$$

a Poisson distribution, the classical stationary distribution of a mutation–selection balance with multiplicative costs [S1, S2]. The cap only matters once $\lambda$ approaches $C$. Without parasites $s = r$ and $\lambda = \epsilon/r$: in the weak-mutation regime almost all hosts are simple. Parasites lower $s$ and so stretch the distribution towards higher complexity.

## C. Mean and variance

Write the steady-state conditions as $c\,x_c = \lambda\,x_{c-1}$ for $0 < c < C$, and $C\,x_C = \lambda\,(x_{C-1} + x_C)$ at the top. Summing over $c = 1, \ldots, C$,

$$\langle c \rangle = \sum_{c=1}^{C} c\,x_c = \lambda \sum_{c=0}^{C} x_c = \lambda. \tag{S57}$$

Multiplying each condition by $c - 1$ and summing,

$$\sum_{c=1}^{C} c(c-1)\,x_c = \lambda \sum_{j=0}^{C-2} j\,x_j + \lambda\,(C-1)\,(x_{C-1} + x_C) = \lambda\,(\langle c \rangle - x_C)\,, \tag{S58}$$

so that $\langle c^2 \rangle = \lambda(\lambda - x_C) + \lambda$ and

$$\boxed{\langle c \rangle = \lambda, \qquad \sigma_c^2 = \lambda\,(1 - x_C^*).} \tag{S59}$$

The ceiling keeps the Poisson mean: hosts that would have spilled above $C$ are collected at $C$, without changing the mean. It removes variance in proportion to the mass at the top. As $\lambda \to C^-$, $x_C^* \to 1$ and $\sigma_c^2 \to 0$.

*a. A dynamical reading: Price's equation.* Multiplying Eq. (S50) by $c$ and summing, using $\sum_c c\,(c - \langle c \rangle) x_c = \sigma_c^2$ and $\sum_{c \geq 1} c\,x_{c-1} - \sum_{c < C} c\,x_c = 1 - x_C$,

$$\frac{d\langle c \rangle}{dt} = Z \left[ -s\,\sigma_c^2 + \epsilon\,(1 - x_C) \right]. \tag{S60}$$

Selection moves the mean in proportion to the variance, and mutation pushes it up at rate $\epsilon$ for every host not yet at the ceiling. At steady state $s\,\sigma_c^2 = \epsilon(1 - x_C)$, which is Eq. (S59) again.

## D. How complexity responds to parasites

The scale $\lambda$ depends on resources and parasites through $s = r - aP/Z$. While simple hosts are present, $f_0 = \epsilon Z$ ties resources to parasites, $Z = (\delta_H + P)/(1 - \epsilon)$: more parasites kill more hosts and free more resources. Along this host steady state, complexity is a function of the parasite load alone,

$$\lambda(P) = \frac{\epsilon}{r - a(1-\epsilon)\dfrac{P}{\delta_H + P}} = \frac{\epsilon\,(\delta_H + P)}{r(\delta_H + P) - a(1-\epsilon)P}. \tag{S61}$$

Its sensitivity to parasites is

$$\frac{d\lambda}{dP} = \frac{a\,\epsilon\,(1-\epsilon)\,\delta_H}{\left[r(\delta_H + P) - a(1-\epsilon)P\right]^2} > 0. \tag{S62}$$

More parasites always mean more complexity. The sensitivity is proportional to the shielding $a$: without shielding, parasites do not change the distribution at all. More importantly, the denominator vanishes at

$$P_\infty = \frac{r\,\delta_H}{a(1-\epsilon) - r}, \tag{S63}$$

which is positive when $a/r > 1/(1-\epsilon)$. At $P = P_\infty$ the net cost $s$ vanishes, and $\lambda$ and its sensitivity diverge. Physical states, with $s > 0$, sit below this load.

*a. The divergence pins the parasite load.* Any finite mean complexity, and in particular any $\lambda \leq C$, is reached at a load just below $P_\infty$. Inverting Eq. (S61),

$$Z^*(\lambda) = \frac{a\,\delta_H}{a(1-\epsilon) - r + \epsilon/\lambda}, \qquad P^*(\lambda) = (1-\epsilon)Z^*(\lambda) - \delta_H, \tag{S64}$$

so that $P_\infty - P^*(\lambda) = O(\epsilon/\lambda)$. Once $\lambda$ is of order one, the parasite load and the resources are fixed to within $O(\epsilon)$. As $\epsilon \to 0$ they reach $P_n = r\delta_H/(a-r)$ and $Z_n = a\delta_H/(a-r)$, the plateau of regime III in the minimal model [Eq. (S29)]. An infinitely sensitive response is the same thing as a pinned load. A tiny change in parasite pressure produces a large change in complexity, so increasing parasite efficiency is absorbed by the shape of the host population and not by the parasite load. This is the mechanism behind regime III, in the minimal model and on the ladder alike.

## E. Closing the loop

Parasites see hosts through the susceptible density, which with linear $\alpha_c$ depends only on the size and the mean of the distribution,

$$S = \sum_c \alpha_c H_c = \Sigma\,(1 - a\langle c\rangle), \qquad \dot{P} = \beta P\,(S - \kappa). \tag{S65}$$

At a coexistence steady state with $H_0, P > 0$ the three conditions are therefore

$$P = (1-\epsilon)Z - \delta_H, \qquad \langle c\rangle = \lambda = \frac{\epsilon Z}{rZ - aP}, \qquad \Sigma\,(1 - a\langle c\rangle) = \kappa. \tag{S66}$$

The first also gives $\dot{\Sigma} = 0$, since $\bar{f} = \epsilon Z - Zs\lambda = 0$. These are Eqs. (S23) of the minimal model, with $x_1$ replaced by $\langle c\rangle$, and the ceiling $C$ does not appear in them. All the results of Sec. S1 E carry over unchanged, for any $C$, as long as $\lambda^* < C$. In particular the exact relation (S25) and its quadratic (S26) give $\Sigma^*$, $P^*$ and $\lambda^*$, and Eq. (S55) then gives the shape.

*a. A parametrization by complexity.* Eq. (S64) gives a more transparent route. Each mean complexity $\lambda \in (0, C)$ fixes $Z^*$ and $P^*$, hence $\Sigma^* = 1 - Z^*$, and the parasite condition then fixes which parasites produce it:

$$\kappa(\lambda) = \Sigma^*(\lambda)\,(1 - a\lambda), \qquad R_0(\lambda) = \frac{S_I}{\kappa(\lambda)}. \tag{S67}$$

Since $dZ^*/d\lambda = a\delta_H\epsilon/\left[\lambda^2\,(a(1-\epsilon) - r + \epsilon/\lambda)^2\right] > 0$, we have $d\kappa/d\lambda = -(dZ^*/d\lambda)(1 - a\lambda) - a\Sigma^* < 0$. The mean complexity therefore increases monotonically with $R_0$ along the whole coexistence branch. It is also the most convenient way to trace the branch numerically.

*b. Regimes.* In the weak-mutation limit the branch follows the minimal model (Sec. S1 E):

- **Regime II**, $1 < R_0 < R_0^\dagger$: $\lambda = O(\epsilon)$. The term $\epsilon/\lambda$ in Eq. (S64) is of order one, parasites deplete hosts, $\Sigma^* \simeq \kappa$, and the distribution stays at its mutation–selection balance.

- **Regime III**, $R_0^\dagger < R_0 < R_0^{\mathrm{pile}}$: $\lambda = O(1)$, so $Z^* \simeq Z_n$, $P^* \simeq P_n$ and $\Sigma^* \simeq \Sigma_n$ are pinned (Sec. S2 D). The parasite condition becomes a linear rule for the mean,

$$\boxed{\langle c\rangle^* = \frac{1}{a}\left(1 - \frac{\kappa}{\Sigma_n}\right), \qquad \frac{d\,(\Sigma_n\langle c\rangle^*)}{d\kappa} = -\frac{1}{a}.} \tag{S68}$$

  The total complexity $\Sigma_n\langle c\rangle^*$ absorbs parasitic pressure at a rate set by the shielding alone, and neither $\epsilon$ nor $C$ enters at all. The cost $r$ enters only through the plateau $\Sigma_n$, so the mean responds at $-1/(a\Sigma_n)$.

- **Regime IV**, $R_0 > R_0^{\mathrm{pile}}$: the population is piled up at $C$ (Sec. S2 G).

The crossover between II and III is at $R_0^\dagger = S_I/\Sigma_n$, as in Eq. (S32). Regime III exists only if $\Sigma_n > 0$, i.e. $a/r > 1/(1-\delta_H)$ as $\epsilon \to 0$ [Eq. (S31)]. Below this shielding, the load needed to make complexity pay is never reached before hosts are driven out: the hosts are depleted along $\Sigma^* \simeq \kappa$, and complexity stays a mutational load.

*c. Check.* For $C = 2$ with the parameters of main-text Fig. 4, Eqs. (S64)–(S67) reproduce the stored steady states, $\Sigma^*$, $P^*$, $\langle c\rangle^*$ and $\sigma_c^2$, to five digits over the whole coexistence branch.

## F. Invasion

Without parasites $s = r$, so the parasite-free distribution is the truncated Poisson with $\lambda_I = \epsilon/r$, and $Z_I$ and $\Sigma_I$ are those of Eq. (S18). Its mean is $\epsilon/r$ for any $C$, so

$$S_I = \Sigma_I\left(1 - \epsilon\,\frac{a}{r}\right), \tag{S69}$$

as in the minimal model, and $R_0 = S_I/\kappa$ has the same meaning. At $P = 0$ the parasite row of the Jacobian is $(0, \ldots, 0, \beta(S_I - \kappa))$, so $\lambda_P = \beta(S_I - \kappa)$ is an exact eigenvalue.

The host block is stable. At $P = 0$, $Zs = rZ$ and Eq. (S50) is $Z$ times the normalized form of the linear chain

$$\dot{h}_c = -\left(rc + \epsilon[c < C]\right) h_c + \epsilon\, h_{c-1}[c \geq 1]. \tag{S70}$$

Its matrix is lower-bidiagonal, with eigenvalues $-\epsilon$ (class 0, the largest), $-rc - \epsilon$ for $0 < c < C$, and $-rC$. The normalized shape converges to the leading eigenvector, with relaxation rates $-Zrc$ for $0 < c < C$ and $-Z(rC - \epsilon)$, all negative. Since $\dot{x}_c$ vanishes at the steady shape for any $\Sigma$, the shape block does not depend on $\Sigma$. The remaining eigenvalue is $\partial\dot{\Sigma}/\partial\Sigma = -\Sigma_I(1 - r\lambda_I) < 0$. Invasion is therefore at $R_0 = 1$ and transcritical, for any $C$.

## G. Pile-up at the ceiling

When all hosts sit at $c = C$, $\dot{P} = 0$ and $f_C = 0$ give

$$\hat{\Sigma} = \hat{H}_C = \frac{\kappa}{1 - aC}, \qquad \hat{Z} = 1 - \frac{\kappa}{1 - aC}, \qquad \hat{P} = \frac{(1 - rC)\hat{Z} - \delta_H}{1 - aC}, \tag{S71}$$

the fully complex state of Eq. (S33), with $r \to rC$ and $a \to aC$. Once complexity has saturated, stronger parasites can only reduce the host density, as $\kappa \propto 1/R_0$.

*a. Stability.* With $H_c = 0$ for $c < C$, the rows of the lower classes involve only the lower classes, and the Jacobian is block-triangular. Its spectrum is the diagonal of the lower-bidiagonal block,

$$\mu_c = f_c - \epsilon\hat{Z} = (C - c)\,\hat{Z}\hat{s} - \epsilon\hat{Z}, \qquad c = 0, \ldots, C - 1, \tag{S72}$$

where we used $f_C = 0$, i.e. $\hat{f}_0 = C\hat{Z}\hat{s}$. To this we add the spectrum of the $(H_C, P)$ block, which has trace $-(1 - rC)\hat{H}_C < 0$ and determinant $\beta(1 - aC)^2\hat{H}_C\hat{P} > 0$. The rates $\mu_c$ are the growth rates of rare hosts below the ceiling. If $\hat{s} \leq 0$ all are negative. If $\hat{s} > 0$ the largest is $\mu_0$, a rare simple host. The piled-up state is thus stable if and only if

$$\mu_0 = (1 - \epsilon)\hat{Z} - \hat{P} - \delta_H < 0 \quad \Longleftrightarrow \quad \frac{\epsilon}{\hat{s}} > C. \tag{S73}$$

It loses stability exactly where the Poisson state reaches $\lambda = C$: a transcritical bifurcation, the counterpart of $x_1^* = \epsilon/s \to 1$ in Eq. (S11). Inserting Eq. (S71), $(1 - aC)\,\mu_0 = \hat{Z}\,[(1 - aC)(1 - \epsilon) - (1 - rC)] + aC\,\delta_H$. This is the calculation of Sec. S1 F with $a \to aC$ and $r \to rC$, so

$$\boxed{\kappa_{\text{pile}} = (1 - aC)\,\frac{aC(1 - \epsilon - \delta_H) - (rC - \epsilon)}{aC(1 - \epsilon) - (rC - \epsilon)}, \qquad R_0^{\text{pile}} = \frac{S_I}{\kappa_{\text{pile}}}.} \tag{S74}$$

As $\epsilon \to 0$, $\kappa_{\text{pile}} \to (1 - aC)\,\Sigma_n$, exactly where Eq. (S68) reaches $\langle c \rangle^* = C$. For $C = 1$ it is $\kappa_{\text{cpx}}$ of Eq. (S37). For the parameters of Fig. 4 it gives $R_0^{\text{pile}} = 17.4517$, the boundary of regime IV in that figure.

## H. Diversity along parasitic pressure

Host density, parasite load and mean complexity are set by the minimal-model conditions for every $C$. The extra classes add the shape of the distribution. As $R_0$ grows through regime III, $\lambda$ rises from $O(\epsilon)$ to $C$, and the variance $\sigma_c^2 = \lambda(1 - x_C^*)$ has two competing factors. The Poisson spread $\lambda$ grows, while the fraction not yet at the ceiling, $1 - x_C^*$, shrinks. The variance is therefore non-monotonic. It first grows with complexity, as parasites push hosts to explore more classes, and then collapses to zero at pile-up. For $C = 2$, Eq. (S55) gives $(x_0^*, x_1^*, x_2^*) = (2 - \lambda,\ \lambda(2 - \lambda),\ \lambda^2)/(2 + \lambda)$ and

$$\sigma_c^2 = \frac{\lambda\,(1 + \lambda)(2 - \lambda)}{2 + \lambda}, \tag{S75}$$

which peaks at $\lambda \simeq 1.08$ with $\sigma_c^2 \simeq 0.67$ (main-text Fig. 4c). For large $C$, $x_C^*$ stays negligible until $\lambda$ is within a few $\sqrt{C}$ of the ceiling. The variance then tracks the Poisson value $\sigma_c^2 \simeq \lambda$ over most of regime III, before collapsing.

### I. Summary

| | Minimal model ($C = 1$) | Ladder ($C$ classes) |
|---|---|---|
| Complexity variable | $x_1$ | $\langle c \rangle = \lambda$ |
| Shape at given $Z, P$ | two classes, $x_1 = \epsilon/s$ | truncated Poisson, Eq. (S55) |
| Invasion | $R_0 = 1$, $S_I = \Sigma_I(1 - a\epsilon/r)$ | same |
| II–III crossover | $R_0^\dagger = S_I/\Sigma_n$ | same |
| Regime III | $x_1^* = (1 - \kappa/\Sigma_n)/a$ | $\langle c \rangle^* = (1 - \kappa/\Sigma_n)/a$ |
| Saturation | $\kappa_{\text{cpx}} \simeq (1 - a)\Sigma_n$ | $\kappa_{\text{pile}} \simeq (1 - aC)\Sigma_n$ |
| Diversity | — | $\sigma_c^2 = \lambda(1 - x_C^*)$, non-monotonic |
| Oscillations | none | possible for $C \geq 2$ |

## S3. NUMERICAL DETECTION OF OSCILLATIONS

The oscillating region of main-text Fig. 4 is located numerically. We do not derive its boundaries analytically.

*a. Steady state.* For each parameter set we compute the coexistence steady state exactly, from the closed-form branch of Sec. S2 E. The free resources $Z^*$ solve a single scalar equation, which we solve to machine precision by bracketing. $P^*$, $\Sigma^*$ and the truncated Poisson shape then follow from Eqs. (S66) and (S55). No time integration enters this step.

*b. Jacobian.* We evaluate the analytic Jacobian of the full $(C+2)$-dimensional system, Eqs. (S44)–(S47), at that steady state. With $\epsilon_c \equiv \epsilon\,[c < C]$, $Z = 1 - \Sigma$ and the Kronecker delta $\delta_{cc'}$, its entries are

$$\frac{\partial \dot{H}_c}{\partial H_{c'}} = \delta_{cc'}\,(f_c - \epsilon_c Z) + \delta_{c-1,c'}\,\epsilon Z - (\rho_c - \epsilon_c)\,H_c - \epsilon\,H_{c-1}[c \geq 1], \tag{S76}$$

$$\frac{\partial \dot{H}_c}{\partial P} = -\alpha_c H_c, \qquad \frac{\partial \dot{P}}{\partial H_c} = \beta\,\alpha_c P, \qquad \frac{\partial \dot{P}}{\partial P} = \beta\,(S - \kappa) = 0, \tag{S77}$$

with $f_c$ from Eq. (S48). At fixed $R_0$, i.e. fixed $\kappa = \delta_P/\beta$, the steady state does not depend on $\beta$ itself. $\beta$ only scales the parasite row of the Jacobian and so sets how fast parasites turn over compared with host mutation. This is why the oscillating region is drawn in the $(R_0, \beta/\epsilon)$ plane in main-text Fig. 4(f).

*c. Criterion.* We compute all eigenvalues $\mu$ of the Jacobian and track the leading one. A Hopf bifurcation is identified where a complex-conjugate pair crosses the imaginary axis, $\operatorname{Re}\mu = 0$ with $\operatorname{Im}\mu \neq 0$. The imaginary part distinguishes it from the transcritical bifurcations of invasion and pile-up, where a real eigenvalue crosses zero. We scan log-spaced grids in $R_0$ and in $\beta/\epsilon$. Where $\max \operatorname{Re}\mu$ changes sign between neighbouring grid points, the boundary is refined by bisection.

*d. Confirmation.* Inside and outside the detected region we integrate the full ODE system for long times (implicit Radau scheme, logarithmic variables), starting from a perturbed steady state. Inside the region, trajectories converge to a limit cycle. Outside it, they return to the steady state. Main-text Fig. 4(b)–(d) shows time averages and the time variance over the cycle, computed from these integrations. The same procedure applied to the minimal model ($C = 1$) finds no oscillating region in the parameter ranges we explore.

*e. Code.* The code that reproduces these computations and all figures is available at `https://github.com/MarcoTuc/complexity-parasites/blob/main/parasites_complexity.ipynb`.

## S4. TUNABLE CURVATURE FUNCTIONAL FAMILY

We probe test the robustness of our results against the linearity assumptions of Eq. (29). We evaluate the steady state complexity distribution for an ensemble of replication and infection rate functions ranging from concave to convex with a parameter $z$, constructed in Appendix S4, with the linear case recovered at $z = 0$. We sweep $z \in [-5, 5]$, which spans a wide range of curvatures.

$$\rho_c = \varphi_z\left(\frac{c}{C_\rho}\right), \qquad \alpha_c = \varphi_z\left(\frac{c}{C_\alpha}\right), \tag{S78}$$

so a single $z$ sets the curvature of the replication cost and of the infection shielding alike, each scaled by its own cap $C_\rho$ and $C_\alpha$. Concave schedules ($z < 0$) hold both rates near their basal values over the first few classes, so early

additions buy little shielding: a locally small $a$, which by Eq. (41) should raise complexity. Indeed concave functions give stationary distributions with higher mean and greater dispersion, convex ones the reverse.

To build the functional family in (S78) we ask for a profile that falls from its basal value of 1 at $c = 0$ to zero at a cap $C$, is monotone in between, and whose curvature is set by a single parameter. With the reduced complexity $u = c/C \in [0, 1]$ we take

$$\varphi_z(u) = \frac{e^{-zu} - e^{-z}}{1 - e^{-z}}, \tag{S79}$$

which satisfies, for every $z$,

$$\varphi_z(0) = 1, \qquad \varphi_z(1) = 0. \tag{S80}$$

Both endpoints are held fixed as $z$ varies: every member of the family starts at the same basal rate and vanishes at the same cap, and only the path between them changes. For $z > 0$ the curve results in early returns: most of the rate is given up over the first few classes, while for $z < 0$ in late returns: the rate is held near its basal value and collapses only near the cap). The linear schedules in the main text correspond to $z = 0$.

## S5. REDUCTION FROM A FULL SUSCEPTIBLE-INFECTED MODEL

The model of the main text treats infection as a single event that kills the host and releases new parasites. Here we show that it is the fast-lysis limit of a standard susceptible–infected–parasite model, and state the conditions under which the reduction holds. We write it for the two host types of the minimal model; since the reduction acts on each class separately, it carries over unchanged to the ladder of Sec. S2.

Let $S_0$ and $S_1$ be uninfected hosts of the two types, $I_0$ and $I_1$ hosts that have been infected but have not yet lysed, and $P$ free parasites. Only uninfected hosts divide, at rates $\rho_0 Z$ and $\rho_1 Z$ limited by the free resources

$$Z = 1 - (S_0 + S_1 + I_0 + I_1), \tag{S81}$$

so that infected hosts also occupy carrying capacity. A fraction $\epsilon$ of the offspring of type-0 hosts are of type 1. Parasites adsorb to uninfected hosts at rates $\alpha_j P S_j$, infected hosts lyse at rate $\gamma_j$ releasing on average $B_j$ free parasites, and hosts and free parasites are lost at rates $\delta_H$ and $\delta_P$. Assuming that adsorption removes the infecting parasite, that there is no superinfection, and that infected hosts neither divide nor change type, the model is

$$\dot{S}_0 = (1 - \epsilon)\rho_0 Z S_0 - \delta_H S_0 - \alpha_0 P S_0, \tag{S82}$$

$$\dot{S}_1 = \rho_1 Z S_1 + \epsilon \rho_0 Z S_0 - \delta_H S_1 - \alpha_1 P S_1, \tag{S83}$$

$$\dot{I}_0 = \alpha_0 P S_0 - (\gamma_0 + \delta_H) I_0, \tag{S84}$$

$$\dot{I}_1 = \alpha_1 P S_1 - (\gamma_1 + \delta_H) I_1, \tag{S85}$$

$$\dot{P} = B_0 \gamma_0 I_0 + B_1 \gamma_1 I_1 - P(\alpha_0 S_0 + \alpha_1 S_1) - \delta_P P. \tag{S86}$$

Lysis is exponentially distributed with rate $\gamma_j$; a fixed latent period could instead be represented by delay terms.

*a. Total hosts.* Define the total host abundance of each type, $H_j = S_j + I_j$. Adding the uninfected and infected equations, the adsorption terms cancel:

$$\dot{H}_0 = (1 - \epsilon)\rho_0 Z S_0 - \delta_H H_0 - \gamma_0 I_0, \tag{S87}$$

$$\dot{H}_1 = \rho_1 Z S_1 + \epsilon \rho_0 Z S_0 - \delta_H H_1 - \gamma_1 I_1. \tag{S88}$$

An infection removes a host from the total only when it lyses (or dies naturally), not at adsorption. Since infected hosts count towards the carrying capacity, $Z = 1 - (H_0 + H_1) = 1 - \Sigma$ exactly.

*b. Fast lysis.* When infection and lysis are fast compared with host growth (at rate $\rho_j Z \leq 1$), host-type switching, and changes in the free-parasite density, the infected compartments relax quickly to

$$I_j \simeq \frac{\alpha_j P S_j}{\gamma_j + \delta_H}, \qquad \frac{I_j}{S_j} \simeq \frac{\alpha_j P}{\gamma_j + \delta_H} \ll 1. \tag{S89}$$

$Z$ depends only on the slow totals $H_j$ and does not affect this separation. The small infected fraction gives $S_j \simeq H_j$, and at the quasi-steady state $\gamma_j I_j = \alpha_j P S_j - \delta_H I_j$, so that

$$-\delta_H H_j - \gamma_j I_j = -\delta_H S_j - \alpha_j P S_j : \tag{S90}$$

the loss of infected hosts through lysis and natural death equals the infection incidence. To leading order, with $\rho_0 = \alpha_0 = 1$, $\rho_1 = 1 - r$ and $\alpha_1 = 1 - a$,

$$\dot{H}_0 \simeq H_0 \left[(1 - \epsilon)Z - P - \delta_H\right], \tag{S91}$$

$$\dot{H}_1 \simeq H_1 \left[(1 - r)Z - (1 - a)P - \delta_H\right] + \epsilon Z H_0, \tag{S92}$$

which are the host equations of the main text. Unlike the parasite equation below, this step does not require $\gamma_j \gg \delta_H$.

*c. Parasites.* Inserting the quasi-steady infected densities into Eq. (S86),

$$\dot{P} \simeq P \left[ \sum_{j=0}^{1} \alpha_j H_j \left( \frac{B_j \gamma_j}{\gamma_j + \delta_H} - 1 \right) - \delta_P \right]. \tag{S93}$$

The term $-1$ accounts for the infecting parasite removed from the free pool at adsorption. If natural host loss during infection is negligible compared with lysis, $\gamma_j \gg \delta_H$, the net number of new free parasites per adsorption is $B_j - 1$. With the same net yield for both host types, $\beta \equiv B_0 - 1 = B_1 - 1$, this gives

$$\dot{P} = P \left[\beta \left(H_0 + (1 - a)H_1\right) - \delta_P\right], \tag{S94}$$

the parasite equation of the main text: $\beta$ is the net parasite yield per infection.

In this limit $H_j$ is both the total and the uninfected abundance of type $j$, and the growth advantage of simple over complex hosts is $f_0 - f_1 = rZ - aP = Zs$, with $s = r - aP/Z$ the net cost of complexity of Eq. (S7).

*d. Validity.* The reduction holds when (i) infected-host lifetimes are short: $\gamma_j^{-1}$ is small compared with the time scales of host growth (at rate $\rho_j Z$), host-type switching, free-parasite loss, and changes in $P$; (ii) infection does not saturate the uninfected population, $\alpha_j P/(\gamma_j + \delta_H) \ll 1$, so that the infected fraction is small; (iii) adsorption is well described by mass action, and each uninfected host receives at most one productive infection; (iv) the yield is approximately constant and, for the common-$\beta$ form, the same for both host types; and (v) lysis is productive, with negligible host death before lysis, or that loss is included through the effective yield in Eq. (S93). The reduction describes the dynamics after the short initial relaxation of $I_0$ and $I_1$; it does not describe long latent periods, lysogeny, superinfection, or host growth during infection.

---

}

\end{document}